\documentclass[lettersize,journal]{IEEEtran}
\usepackage{amsmath,amsfonts}
\usepackage{algorithmic}
\usepackage{algorithm}
\usepackage{array}
\usepackage[caption=false,font=normalsize,labelfont=sf,textfont=sf]{subfig}
\usepackage{textcomp}
\usepackage{stfloats}
\usepackage{url}
\usepackage{verbatim}
\usepackage{graphicx}
\usepackage{cite}
\usepackage{multirow}
\usepackage{graphicx}

\begin{document}

\title{NIQIA: A General Non-Intrusive Framework for Speech Quality and Intelligibility Assessment}
%
%
%

\author{
    Wenyu~Luo,
    Nan~Ding,
    Toshio~Irino,
    Xunquan~Chen,
    Yuki~Kameyama,
    and~Jinhui~Chen%
    \thanks{
        Wenyu Luo, Nan Ding, Yuki Kameyama,
        and Jinhui Chen are with
        the Graduate School of Systems Engineering,
        Wakayama University, Wakayama, Japan.
    }%
    \thanks{
        Toshio Irino is with
        the Center for Innovative and Joint Research,
        Wakayama University, Wakayama, Japan.
    }%
    \thanks{
        Xunquan Chen is with the Prefectural University
        of Hiroshima, Hiroshima, Japan.
    }%
    \thanks{
    This work was supported in part by the
    Japan Society for the Promotion of Science (JSPS)
    KAKENHI under Grant Nos. 24K02961 and 25K17084.
}%
    \thanks{
        Corresponding author: Jinhui Chen
        (e-mail: ckinki@wakayama-u.ac.jp).
    }%
    \thanks{This work has been submitted to the IEEE
for possible publication. Copyright may be
transferred without notice, after which this
version may no longer be accessible.}
}


\markboth{PREPRINT SUBMITTED TO IEEE TASLP}
{PREPRINT SUBMITTED TO IEEE TASLP}

\maketitle

\begin{abstract}
Objective assessment of speech quality and intelligibility is essential for many speech processing tasks. Many widely used objective metrics are intrusive, requiring a clean reference signal together with the degraded or processed speech, which restricts their applicability in real-world scenarios. Although recent deep learning-based non-intrusive approaches remove this requirement, many of them are designed for specific metrics or rely on task-dependent architectures, reducing their flexibility across different assessment targets.

In this study, we propose \textbf{NIQIA}, a general deep learning-based framework for non-intrusive speech quality and intelligibility assessment. The proposed framework can be trained to predict a wide range of objective metrics, including STOI, ESTOI, HASPI, PESQ, VISQOL, and HASQI, without requiring metric-specific architectural redesign. By changing the target metric labels during training, \textbf{NIQIA} can be adapted to different speech quality and intelligibility assessment tasks within a common framework.

To enhance temporal sequence modeling, we further introduce \textbf{DFRPE} (Derivative Feature Relative Positional Encoding), a learnable relative positional encoding method based on derivative-aware distance features. DFRPE generates relative positional biases in a data-driven manner, allowing the attention-based module to flexibly incorporate temporal order information. Comparative experiments show that the effect of positional encoding is metric-dependent, and that DFRPE achieves strong and stable performance across several target metrics.

Experimental results on multiple objective assessment targets demonstrate that \textbf{NIQIA} achieves competitive performance compared with existing non-intrusive assessment models. These results indicate that the proposed framework provides a flexible and effective solution for non-intrusive speech quality and intelligibility assessment.
\end{abstract}

\begin{IEEEkeywords} Non-intrusive speech assessment, speech quality assessment, speech intelligibility assessment, hearing loss, positional encoding. 

\end{IEEEkeywords}

\section{Introduction}
\IEEEPARstart{A}{ssessing} speech intelligibility and speech quality is a foundational component of contemporary speech technology. Speech quality refers to the overall perceptual quality of a speech signal, encompassing attributes such as naturalness, clarity, and audible distortions, whereas speech intelligibility measures the extent to which the linguistic content can be correctly understood. These perceptual metrics play a key role in quantifying the performance of speech enhancement algorithms in challenging acoustic environments, such as those involving noise, reverberation, or distortion \cite{li2021multi,loizou2007speech}. They are also essential for evaluating the extent to which hearing aids and cochlear implants improve speech understanding for individuals with hearing loss \cite{kates2022overview}. In addition, these metrics are critical for analysing how signal degradation affects the performance of automatic speech recognition (ASR) systems \cite{tu22b_interspeech}, and for determining whether converted speech preserves linguistic content and remains intelligible \cite{wang23qa_interspeech}.

Methods for evaluating speech quality and speech intelligibility can generally be categorized into two main types from the perspective of evaluation methodology: subjective evaluation methods based on listening tests, and objective evaluation methods relying on various computational metrics. Both types of approaches have been widely adopted in the field of speech processing and play important roles in different application scenarios.
For subjective evaluation methods, in the context of speech intelligibility assessment, a direct and commonly used approach is to conduct listening tests, where intelligibility is quantified as the proportion of words correctly identified by listeners relative to the total number of presented words~\cite{barker20221st,barker20242nd}. In the case of speech quality assessment, the Mean Opinion Score (MOS)~\cite{international1996methods} is a widely used subjective evaluation criterion, typically ranging from 1 to 5, and is employed to reflect the perceived naturalness, clarity, and overall listening experience of a speech signal.
Although subjective listening tests are generally regarded as the most direct and accurate way to reflect human auditory perception, they often require a large number of participants, carefully designed experimental procedures, and controlled testing conditions. This results in significant time and labor costs, and imposes strict requirements on experimental environments, thereby greatly limiting their applicability in large-scale scenarios or real-time systems.

\begin{figure}[!t]
\centering
\includegraphics[width=\columnwidth]{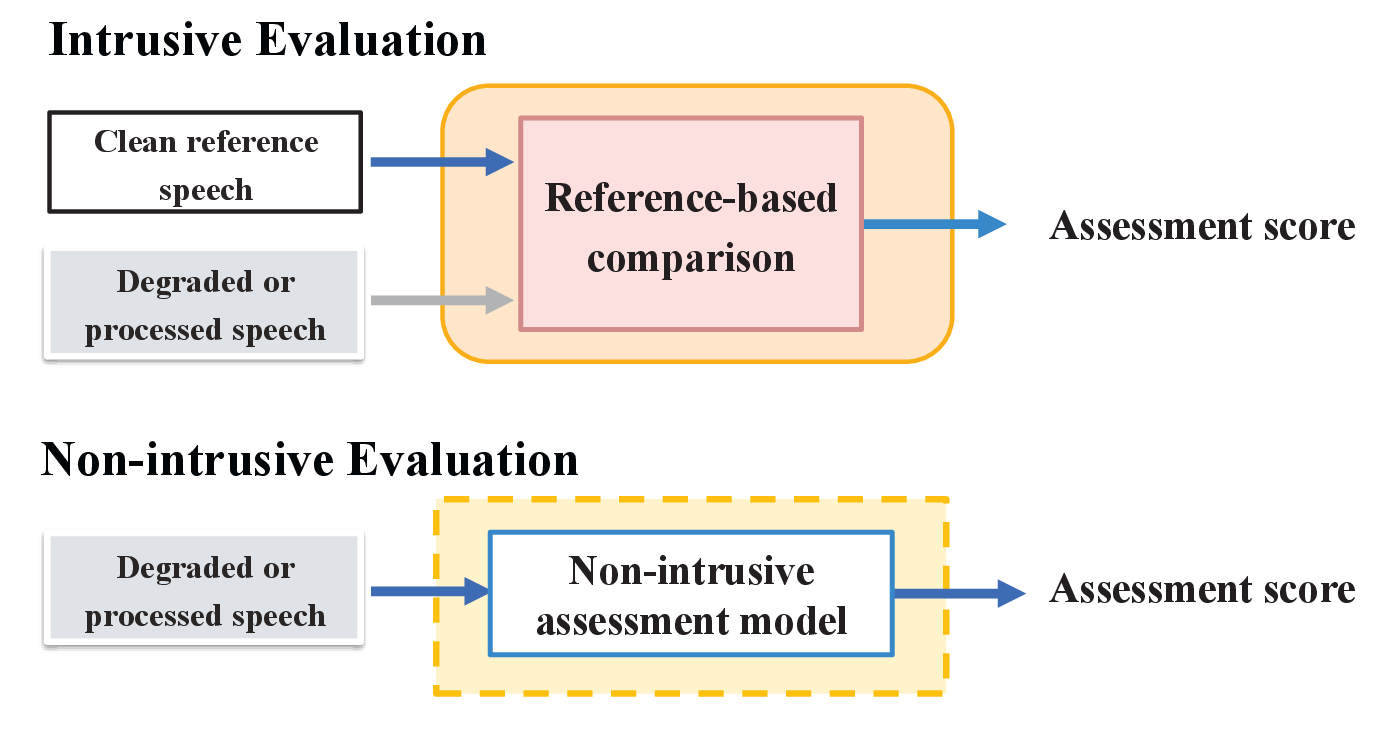}
\caption{Comparison between intrusive and non-intrusive objective speech assessment methods. Intrusive evaluation requires both clean reference speech and degraded or processed speech to compute an assessment score, whereas non-intrusive evaluation predicts the score directly from degraded or processed speech without requiring a clean reference signal.}
\label{fig:intrusive_nonintrusive_assessment}
\end{figure}

To address the limitations of subjective evaluation in terms of efficiency and scalability, a variety of objective evaluation metrics have been proposed and are commonly used as alternatives to subjective listening tests, enabling more efficient and automated assessment of speech quality and intelligibility.
As shown in Fig.~\ref{fig:intrusive_nonintrusive_assessment}, objective speech evaluation methods can generally be categorized into two main types: intrusive and non-intrusive approaches. Intrusive methods estimate speech quality or intelligibility by comparing degraded or processed speech signals with their corresponding clean reference signals, whereas non-intrusive methods predict assessment scores directly from degraded or processed speech without requiring clean reference signals.
In terms of speech quality assessment, representative intrusive methods include Perceptual Evaluation of Speech Quality (PESQ) \cite{rix2001perceptual}, Perceptual Objective Listening Quality Analysis (POLQA) \cite{beerends2013perceptual}, Virtual Speech Quality Objective Listener (ViSQOL) \cite{hines2015visqol}, and Hearing Aid Speech Quality Index (HASQI) \cite{kates2010hearing,kates2014hearing}. For speech intelligibility assessment, commonly used methods include the Short-Time Objective Intelligibility (STOI) \cite{taal2011algorithm}, extended STOI (ESTOI) \cite{jensen2016algorithm}, and Hearing Aid Speech Perception Index (HASPI) \cite{kates2014haspi,kates2021hearing}.
Although intrusive methods generally exhibit high correlation with subjective listening test results, their performance depends on the availability of clean reference signals. However, in practical scenarios, clean speech is often difficult or even impossible to obtain. This limitation significantly restricts the applicability and practicality of intrusive methods in real-world environments.
To eliminate the dependence on clean reference signals, non-intrusive speech assessment methods have been investigated. In particular, recent deep learning-based approaches have shown strong potential by learning mappings from degraded speech signals to objective or subjective assessment scores. However, many existing methods are designed for specific assessment targets or a limited set of predefined metrics, which restricts their flexibility when adapting to different speech evaluation criteria.

To address these limitations, we introduce \textbf{NIQIA}, a general non-intrusive framework for speech quality and intelligibility assessment. The proposed framework supports different objective assessment metrics without requiring metric-specific
architectural redesign, while separate models are trained for different target metrics. In this study, \textbf{NIQIA} is applied to a diverse set of speech quality and intelligibility metrics, including STOI, ESTOI, HASPI, PESQ, VISQOL, and HASQI.
\textbf{NIQIA} takes raw speech waveforms as input and extracts multiple types of acoustic features. Specifically, conventional spectral features are first obtained using the Short-Time Fourier Transform (STFT). In parallel, a Sinc-based convolutional network \cite{ravanelli2018speaker} is employed to process the raw waveform, enabling the extraction of perceptually relevant auditory features. The resulting feature representations are then temporally aligned and integrated to form a unified sequence representation.
Considering that certain speech evaluation metrics, such as HASPI and HASQI, explicitly involve hearing loss modeling, an audiogram is introduced as an additional input to the model. The audiogram is represented as a vector and incorporated as a conditional feature into the integrated acoustic representation, allowing the model to adapt its feature representation according to individual auditory characteristics.Subsequently, convolutional neural network (CNN) layers \cite{simonyan2014very} are applied to the joint feature representation to capture local time--frequency patterns. An attention-based sequence modeling module \cite{vaswani2017attention} is then employed to model contextual dependencies, enabling the extraction of salient and correlated information within the sequence. Finally, the model outputs the predicted score of the target speech quality or intelligibility metric.
Since the proposed framework employs an attention-based sequence modeling module, positional information is important for capturing temporal order in speech sequences. Motivated by this, we introduce \textbf{DFRPE} (Derivative Feature Relative Positional Encoding), a learnable relative positional encoding method based on derivative-aware distance features. DFRPE generates relative positional biases in a data-driven manner, providing the attention-based module with a flexible way to incorporate temporal order information within the proposed non-intrusive speech assessment framework.

\section{Related Work}

\subsection{Deep Learning-Based Non-Intrusive Speech Assessment}

To eliminate the dependence on clean reference signals, various non-intrusive speech assessment methods have been proposed. Traditional approaches typically rely on statistical properties of speech signals or psychoacoustic features related to human speech perception \cite{feng2022nonintrusive}. Representative methods include Modulation Spectrum Area (ModA) \cite{chen2013predicting} and Speech-to-Reverberation Modulation Energy Ratio (SRMR) \cite{falk2010non}.

In recent years, deep learning-based approaches have advanced non-intrusive speech assessment by learning mappings between degraded speech signals and objective or subjective assessment scores without requiring clean reference speech \cite{ooster2018prediction,ooster2019improving,gamper2019intrusive,avila2019non,reddy2021dnsmos}. For speech quality assessment, Quality-Net \cite{Fu2018QualityNetAE} employs a bidirectional long short-term memory (BLSTM) architecture to predict Perceptual Evaluation of Speech Quality (PESQ) scores. MOSNet \cite{lo19_interspeech} extends deep learning-based assessment to Mean Opinion Score (MOS) prediction, while MBNet \cite{leng2021mbnet} further models individual listener biases. Metric-Net \cite{yu21_interspeech} formulates PESQ prediction as a classification task, and DeePMOS \cite{liang23d_interspeech} models the uncertainty of subjective ratings by predicting the MOS distribution.
For speech intelligibility assessment, STOI-Net \cite{9306495} combines convolutional neural networks (CNNs), BLSTM layers, and an attention mechanism to predict Short-Time Objective Intelligibility (STOI) scores.
Several studies have also explored unified frameworks for predicting multiple assessment metrics. AMSA \cite{9053366}, MOSA-Net \cite{9905733}, MOSA-Net+ \cite{zezario2024study}, and HASA-Net \cite{9687972} support the estimation of speech quality- and intelligibility-related metrics, including PESQ, STOI, HASQI, and HASPI, demonstrating the potential of multi-task learning for non-intrusive speech assessment.

Despite these advances, existing approaches often focus on specific assessment targets or a predefined set of metrics, with architectures and training objectives tailored to their respective tasks. This motivates the development of a more flexible framework that can accommodate diverse speech quality and intelligibility metrics without requiring metric-specific architectural redesign.


\subsection{Positional Encoding in Attention-Based Models}

The self-attention mechanism in Transformer-based architectures enables interactions among tokens but does not inherently represent their positional order \cite{vaswani2017attention,dufter2022position}. Positional encoding is therefore essential for incorporating sequential information into attention-based models.

\begin{figure}[!t]
	\centering
	\includegraphics[width=\columnwidth]{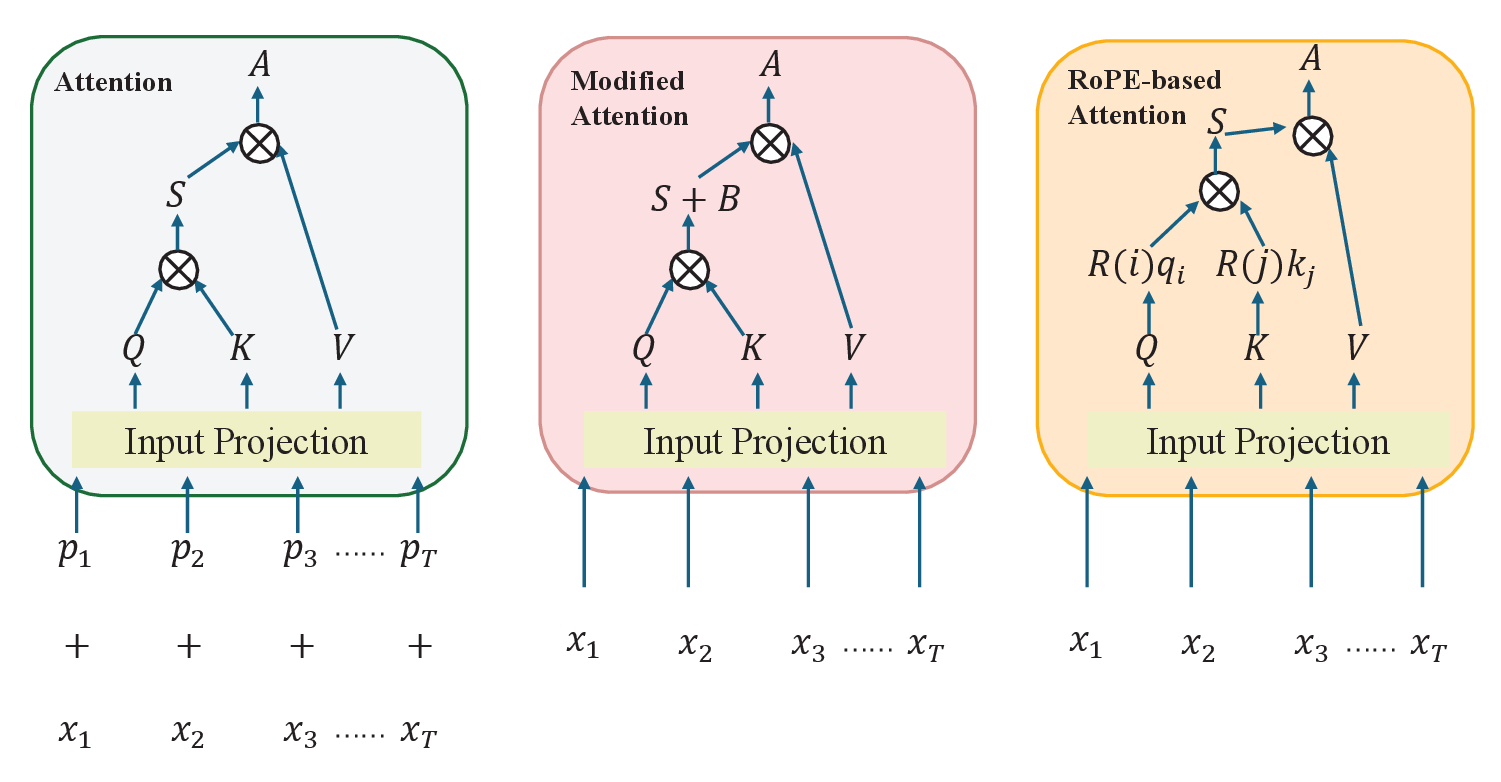}
	\caption{Conceptual comparison of absolute positional encoding, relative positional bias, and rotary positional embedding (RoPE). Absolute positional encoding adds positional embeddings to input representations, relative positional bias modifies attention logits, and RoPE applies position-dependent rotations to query and key vectors.}
	\label{fig:pe_comparison}
\end{figure}

Existing positional encoding methods can be broadly categorized into absolute positional encoding, relative positional encoding, and multiplicative approaches. Their conceptual differences are illustrated in Fig.~\ref{fig:pe_comparison}.
Absolute positional encoding represents each position using a predefined or learnable embedding. A representative example is the sinusoidal positional encoding introduced in the original Transformer \cite{vaswani2017attention}, which uses sine and cosine functions at different frequencies to encode positional information.
In contrast, relative positional encoding models positional relationships between tokens and incorporates them into the attention computation. A general form of additive relative positional bias is given by
\begin{equation}
	\mathbf{S}
	=
	\frac{\mathbf{Q}\mathbf{K}^{\top}}{\sqrt{d_h}}
	+
	\mathbf{B},
\end{equation}
where $\mathbf{S}$ denotes the pre-softmax attention logits, $d_h$ is the dimension of each attention head, and $\mathbf{B}\in\mathbb{R}^{T\times T}$ is the relative positional bias matrix. Each element $B_{i,j}$ represents the positional bias between the $i$-th query token and the $j$-th key token.
Representative relative positional bias methods include T5 relative position bias \cite{raffel2020exploring}, ALiBi \cite{press2022train}, KERPLE \cite{chi2022kerple}, and Sandwich \cite{chi2023dissecting}. T5 employs learnable biases associated with bucketed relative distances, while ALiBi introduces a linear distance-dependent bias. KERPLE uses kernel-inspired logarithmic or power functions with learnable parameters, whereas Sandwich adopts a cosine-based functional form to represent relative positional relationships.
In addition, rotary positional embedding (RoPE) \cite{su2024roformer} incorporates positional information through position-dependent rotations of query and key vectors, allowing relative positional relationships to be reflected implicitly in attention scores.

Although these positional encoding methods have been widely applied to general sequence modeling, many were originally developed for natural language processing rather than speech assessment. Moreover, several relative positional bias methods rely on predefined functional forms, such as linear, logarithmic, power, or cosine-based functions. These forms may limit their flexibility in modeling the variable temporal structures of speech, particularly when the importance of relative positional relationships differs across assessment metrics. Therefore, a learnable relative positional encoding mechanism that can adapt to different assessment targets may benefit non-intrusive speech quality and intelligibility prediction.

\section{PROPOSED METHODS}
In this section, we present the proposed \textbf{NIQIA} for non-intrusive speech quality and intelligibility assessment. We first describe the overall architecture, including acoustic feature extraction, audiogram conditioning, sequence modeling, and attention-based pooling. We then introduce DFRPE as a learnable relative positional encoding module designed to enhance temporal sequence modeling within the proposed framework.

\begin{figure*}[!t]
\centering
\includegraphics[width=0.95\textwidth]{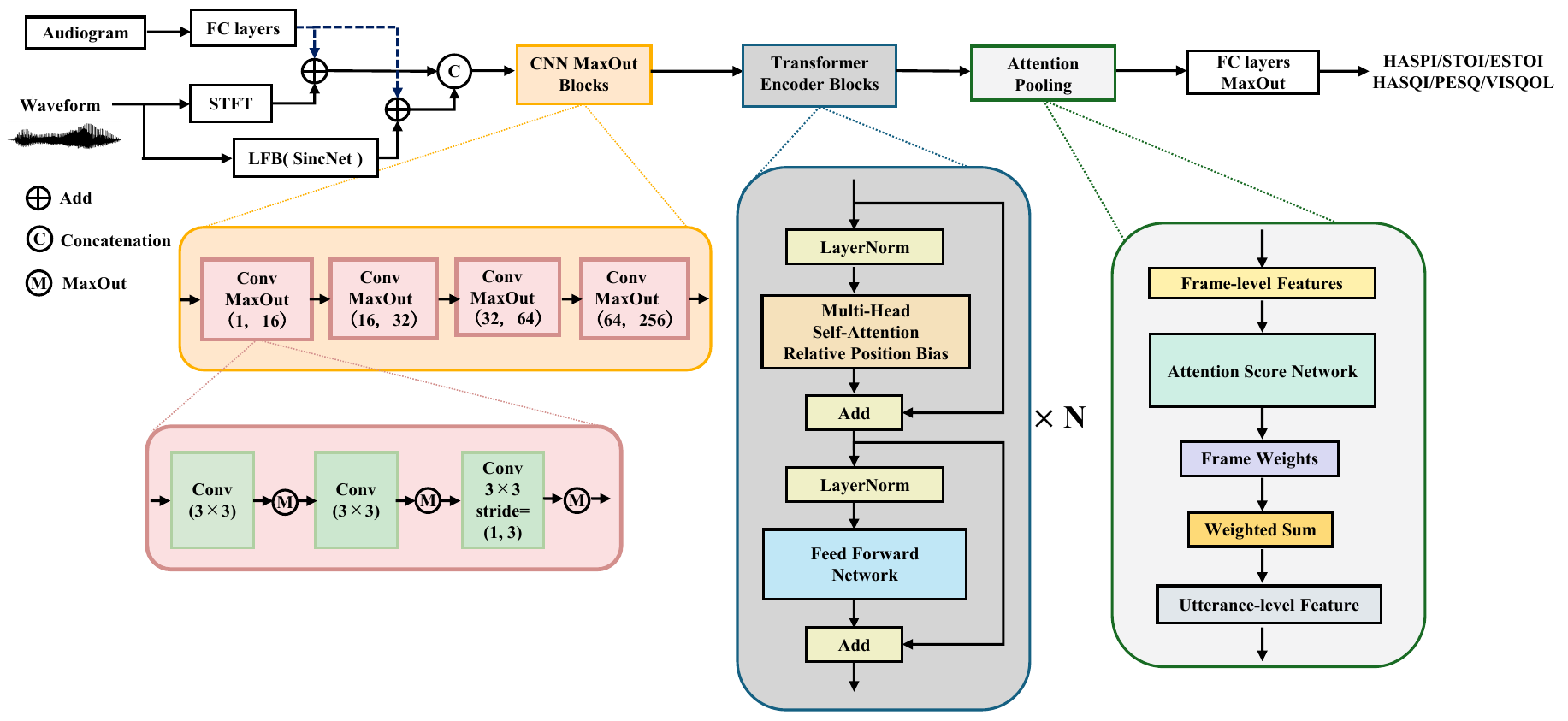}
\caption{Overall architecture of the proposed \textbf{NIQIA} for non-intrusive speech quality and intelligibility assessment. The number of Transformer encoder blocks is denoted by $N$, where $N=3$ is used for intelligibility prediction and $N=1$ is used for quality prediction.}
\label{fig:niqia_net_overview}
\end{figure*}

\subsection{NIQIA}
Fig.~\ref{fig:niqia_net_overview} illustrates the overall architecture of the proposed framework. \textbf{NIQIA} takes raw speech waveforms as input and jointly exploits acoustic and auditory information for speech quality and intelligibility prediction.

For the input speech signal, conventional spectral features are first extracted using the Short-Time Fourier Transform (STFT). In parallel, learnable filter bank (LFB) features based on SincNet are extracted directly from the raw waveform to capture perceptually relevant auditory information. After temporal alignment, the STFT and LFB feature sequences are concatenated along the feature dimension to form a unified representation.
Considering that certain speech evaluation metrics, such as HASPI and HASQI, explicitly involve hearing loss modeling, listener audiograms are further incorporated as auxiliary inputs. Specifically, the audiogram is represented as a vector and projected through a multilayer perceptron (MLP) to match the dimensionality of the acoustic features. The projected audiogram features are then injected into the acoustic representation through element-wise addition, resulting in hearing-aware feature representations.
Subsequently, the fused features are fed into a convolutional neural network (CNN) encoder to capture local time–frequency patterns while progressively compressing the frequency dimension, thereby producing compact high-level representations. The resulting features are then passed to a Transformer encoder to model long-range contextual dependencies and global temporal information. The number of Transformer encoder blocks is denoted by $N$, where $N=3$ is used for intelligibility prediction and $N=1$ is used for quality prediction.
Finally, Attention Pooling is employed to aggregate frame-level representations into an utterance-level embedding, which is subsequently fed into fully connected regression layers to produce the final speech quality or intelligibility metric prediction.

\subsubsection{Auditory front-end feature extractor}


Following previous work~\cite{9905733}, the proposed \textbf{NIQIA} employs both spectral features derived from the STFT and LFB features based on SincNet~\cite{ravanelli2018speaker} as input features. In SincNet, the lower and upper cutoff frequencies of each filter, denoted by $f_1$ and $f_2$, are treated as learnable parameters that define the filter passband. The resulting filter response in the time domain is expressed as the difference of two sinc functions:
\begin{equation}
g[n, f_1, f_2]
=
2f_2\,\mathrm{sinc}(2\pi f_2 n)
-
2f_1\,\mathrm{sinc}(2\pi f_1 n),
\end{equation}
where $n$ denotes the temporal index over the kernel length $L$, while $f_1$ and $f_2$ represent the learnable lower and upper cutoff frequencies, respectively. This band-limited parameterization facilitates the extraction of perceptually relevant narrowband information and contributes to stable training.

The STFT feature sequence and the LFB feature sequence are both extracted from the input waveform, producing feature representations of size $257$ for each branch. After temporal alignment, the two feature streams are concatenated along the feature dimension to form a unified representation,
\begin{equation}
\mathbf{F}
\in
\mathbb{R}^{B \times T \times 514},
\end{equation}
where $B$ denotes the batch size and $T$ represents the temporal length of the feature sequence. Since the two feature representations are concatenated in the feature dimension, the resulting feature size becomes $514$.

\subsubsection{Incorporation of Audiograms}

In \textbf{NIQIA}, listener-specific hearing characteristics are incorporated through audiograms as conditioning features. Each audiogram is represented as a 6-dimensional vector containing hearing loss information of the listener.
The mini-batch of size $B$ used during training is constructed from samples formed by pairing speech signals with their corresponding listener audiograms. Specifically, each sample consists of an input speech signal and an associated 6-dimensional audiogram vector.
The audiograms 
$\left(\in \mathbb{R}^{B \times 6}\right)$ 
are projected through a two-layer multilayer perceptron (MLP), producing a conditioning vector
\begin{equation}
\mathbf{c}
\in
\mathbb{R}^{B \times 257},
\end{equation}
which matches the dimensionality of the acoustic feature representations. The conditioning vector is subsequently broadcast along the temporal axis to obtain
\begin{equation}
\tilde{\mathbf{c}}
\in
\mathbb{R}^{B \times T \times 257}.
\end{equation}
The resulting conditioning representation is injected into both STFT and LFB feature branches through element-wise addition:
\begin{equation}
\tilde{\mathbf{F}}_{STFT}
=
\mathbf{F}_{STFT}
+
\tilde{\mathbf{c}},
\end{equation}
\begin{equation}
\tilde{\mathbf{F}}_{LFB}
=
\mathbf{F}_{LFB}
+
\tilde{\mathbf{c}}.
\end{equation}
As a result, the conditioned features incorporate listener-specific hearing information, enabling the model to generate hearing-aware feature representations that adapt to individual auditory characteristics.

\subsubsection{Convolutional Layers with Maxout Activation}

The fused feature representation obtained in the previous stage is subsequently fed into convolutional neural network (CNN) layers to extract local time--frequency patterns and generate high-level feature representations. In conventional CNN architectures, nonlinear activation functions such as ReLU~\cite{nair2010rectified} are commonly employed. In contrast, the proposed \textbf{NIQIA} adopts Maxout activation~\cite{goodfellow2013maxout}.
Unlike fixed activation functions, Maxout dynamically selects the maximum response among multiple linear transformations, allowing the activation shape to adapt to the training data and improving the representation capability for nonlinear features. The Maxout activation function is defined as
\begin{equation}
\mathrm{Maxout}(X)
=
\max_{i=1,\dots,n}
\left(
\mathbf{w}_i^{\mathrm{T}}X+b_i
\right),
\end{equation}
where $X$ denotes the input vector, and $\mathbf{w}_i^{\mathrm{T}}X+b_i$ represents the $i$-th linear transformation. The maximum response among these transformations is selected as the activation output.

In \textbf{NIQIA}, four convolutional blocks with Maxout activation are employed to progressively extract local acoustic patterns while compressing the frequency dimension. This hierarchical structure enables the model to generate compact feature representations for subsequent Transformer encoding.

\subsubsection{Attention Pooling}

Previous studies~\cite{9306495,9905733,zezario2024study,9687972} commonly obtain frame-level embeddings from the Transformer encoder and directly estimate frame-level scores using multilayer perceptrons (MLPs). The final utterance-level score is then obtained by averaging the frame-level predictions through Global Average Pooling (GAP). 
However, in practical speech evaluation tasks, not all frames contribute equally to the final quality or intelligibility score. Frames containing rich speech information or severe distortions may have a greater impact on the perceptual evaluation result, whereas silent or less informative frames usually contribute less. Therefore, simple averaging may dilute important information and reduce the effectiveness of the learned representations.
To alleviate this issue, some studies introduce frame-level supervision together with utterance-level objectives. Specifically, frame-level losses are additionally computed to guide feature learning. However, obtaining frame-level ground-truth labels is difficult in practice. Consequently, the utterance-level score is often directly assigned to all frames as supervision, implicitly assuming equal importance among frames. Such an assumption may not adequately reflect the actual contribution of individual frames.

To address this limitation, the proposed \textbf{NIQIA} employs Attention Pooling to adaptively aggregate frame-level representations. The complete procedure of the Attention Pooling-based metric prediction module is shown in Algorithm~\ref{alg:attention_metric_prediction}. Specifically, given the Transformer output $\mathbf{H}=[\mathbf{h}_1,\ldots,\mathbf{h}_T] \in \mathbb{R}^{B \times T \times C}$, an attention MLP, denoted as $\mathrm{MLP}_{att}$, is used to compute the frame-level attention score $s_t$ for each frame. The normalized attention weight $\alpha_t$ is then obtained as
\begin{equation}
\alpha_t
=
\frac{
\exp(s_t)
}{
\sum_{i=1}^{T}
\exp(s_i)
},
\end{equation}
where $s_t$ denotes the attention score of the $t$-th frame and $\alpha_t$ represents its normalized importance weight. The utterance-level representation is then computed as
\begin{equation}
\mathbf{u}
=
\sum_{t=1}^{T}
\alpha_t
\mathbf{h}_t,
\end{equation}
where $\mathbf{h}_t$ denotes the Transformer embedding of the $t$-th frame. The resulting representation $\mathbf{u}$ is then fed into a regression MLP, denoted as $\mathrm{MLP}_{reg}$, to predict the target speech quality or intelligibility metric score $\hat{y}$.
By assigning different weights to different frames, Attention Pooling enables the model to focus on informative regions and generate more discriminative utterance-level representations for speech quality and intelligibility prediction.

%
%
%
%
%
\begin{algorithm}[t]
\caption{Attention Pooling-Based Metric Prediction}
\label{alg:attention_metric_prediction}
\begin{algorithmic}[1]
\STATE \textbf{Input:} Transformer output 
$\mathbf{H}=[\mathbf{h}_1,\ldots,\mathbf{h}_T] \in \mathbb{R}^{B \times T \times C}$
\STATE \textbf{Output:} Predicted target metric score $\hat{y}$

\STATE Compute frame-level attention scores:
\STATE \hspace{0.5cm} $s_t = \mathrm{MLP}_{att}(\mathbf{h}_t), \quad t=1,\ldots,T$

\STATE Normalize the scores over the temporal dimension:
\STATE \hspace{0.5cm} $\alpha_t =
\frac{\exp(s_t)}{\sum_{i=1}^{T}\exp(s_i)}$

\STATE Aggregate frame-level representations:
\STATE \hspace{0.5cm} $\mathbf{u} =
\sum_{t=1}^{T} \alpha_t \mathbf{h}_t,
\quad \mathbf{u} \in \mathbb{R}^{B \times C}$

\STATE Predict the target metric score:
\STATE \hspace{0.5cm} $\hat{y} = \mathrm{MLP}_{reg}(\mathbf{u})$

\STATE \textbf{return} $\hat{y}$
\end{algorithmic}
\end{algorithm}

\subsubsection{Loss Function}

The proposed \textbf{NIQIA} is trained in an end-to-end manner by minimizing the mean squared error (MSE) between the predicted metric score and the corresponding ground-truth value. The objective function is defined as
\begin{equation}
\mathcal{L}_{MSE}
=
\frac{1}{M}
\sum_{i=1}^{M}
(y_i-\hat{y}_i)^2,
\end{equation}
where $y_i$ and $\hat{y}_i$ denote the ground-truth and predicted metric scores, respectively, and $M$ represents the number of training samples.

\subsection{Transformer Encoder with DFRPE}

In the attention mechanism, each token interacts with all other tokens in the sequence. 
However, the standard attention formulation is permutation-invariant and lacks the ability to explicitly distinguish positional order, i.e., it cannot inherently differentiate whether one token appears before or after another. 
This limitation may lead to suboptimal modeling of sequential relationships and introduce ambiguity in the attention computation.

To mitigate this limitation, a common approach is to incorporate positional encoding into the attention mechanism, providing information about the relative ordering of input tokens. 
In this work, we propose a relative positional encoding method termed \textbf{DFRPE} (Derivative Feature Relative Positional Encoding). 
Unlike absolute positional encoding, the proposed method models positional relationships by introducing a learnable bias term directly into the attention logits.
Specifically, the attention computation is modified as:
\begin{equation}
	\mathbf{S} = \frac{\mathbf{Q}\mathbf{K}^\top}{\sqrt{d_h}} + \mathbf{B},
	\label{eq:attention_bias}
\end{equation}
where $\mathbf{B} \in \mathbb{R}^{T \times T}$ denotes the relative positional bias matrix.
Each element of $\mathbf{B}$ is defined as:
\begin{equation}
	B_{i,j} = g_\theta(i - j),
	\label{eq:relative_bias}
\end{equation}
where $g_\theta(\cdot)$ is a learnable nonlinear mapping function.
A natural implementation of $g_\theta(\cdot)$ is to parameterize it using a neural network such as an MLP. 
However, in practice, the range of the relative distance $i - j$ varies with the input sequence length and can become arbitrarily large for long sequences. 
This variability results in unstable input distributions for the MLP, which may hinder its generalization capability.
To alleviate this issue, we introduce a distance compression mechanism. 
Specifically, the compressed relative distance is defined as:
\begin{equation}
u_{ij} = \operatorname{sign}(i - j)\,\log\big(1 + c\,|i - j|\big),
\label{eq:distance_compression}
\end{equation}
where $c > 0$ is a learnable parameter that controls the compression strength. 
This transformation reduces the dynamic range of the relative distance while preserving directional information. 
Nevertheless, even after compression, using the compressed distance alone may provide limited representation capacity for modeling complex relative positional patterns.

In non-causal attention, each token attends to both preceding and succeeding tokens. 
Therefore, relative positional modeling should preserve directional information, i.e., distinguish the cases $i > j$ and $i < j$. 
Symmetric transformations such as squaring the distance would remove such directional information, which motivates the use of the sign-preserving formulation in Eq.~(\ref{eq:distance_compression}).
\begin{algorithm}[t]
\caption{Derivative Feature Relative Positional Encoding}
\label{alg:dfrpe}
\begin{algorithmic}[1]

\STATE \textbf{Input:} Input sequence 
$\mathbf{X} \in \mathbb{R}^{B \times T \times C}$, 
learnable parameter $c>0$, and parameters 
$\theta=\{\mathbf{W}_1,\mathbf{W}_2,\mathbf{b}_1,\mathbf{b}_2\}$

\STATE \textbf{Output:} Output sequence 
$\mathbf{Y} \in \mathbb{R}^{B \times T \times C}$

\STATE Project the input into query, key, and value representations:
\STATE \hspace{0.5cm} 
$\mathbf{Q} \leftarrow \mathbf{X}\mathbf{W}_Q,\quad
 \mathbf{K} \leftarrow \mathbf{X}\mathbf{W}_K,\quad
 \mathbf{V} \leftarrow \mathbf{X}\mathbf{W}_V$

\STATE Form the relative distance matrix:
\STATE \hspace{0.5cm} 
$D_{ij} = i-j$

\STATE Apply logarithmic distance compression:
\STATE \hspace{0.5cm} 
$U_{ij} = \operatorname{sign}(D_{ij}) \log(1+c|D_{ij}|)$

\STATE Derive the feature basis from the compressed distance:
\STATE \hspace{0.5cm} 
$F_0 = \frac{1}{1+U^2},\quad
 F_1 = \frac{-2U}{(1+U^2)^2},\quad
 F_2 = \frac{-2+6U^2}{(1+U^2)^3}$

\STATE Construct the derivative feature vector:
\STATE \hspace{0.5cm} 
$\mathbf{Z}_{ij} =
\left[
F_0,\,
F_1,\,
F_2
\right]^{\top}$

\STATE Generate the positional bias through nonlinear mapping:
\STATE \hspace{0.5cm} 
$B_{ij} =
\mathbf{W}_2 \sigma(\mathbf{W}_1 \mathbf{Z}_{ij}+\mathbf{b}_1)+\mathbf{b}_2$

\STATE Add the positional bias to the attention logits:
\STATE \hspace{0.5cm} 
$\mathbf{S} =
\frac{\mathbf{Q}\mathbf{K}^{\top}}{\sqrt{d_h}} + \mathbf{B}$

\STATE Normalize the logits along the temporal dimension:
\STATE \hspace{0.5cm} 
$\mathbf{A} \leftarrow \operatorname{softmax}(\mathbf{S})$

\STATE Obtain the output representation:
\STATE \hspace{0.5cm} 
$\mathbf{Y} \leftarrow \mathbf{A}\mathbf{V}$

\STATE \textbf{return} $\mathbf{Y}$

\end{algorithmic}
\end{algorithm}
Based on the compressed distance $u_{ij}$, we further enhance the expressive power of the model by incorporating derivative features. 
Specifically, we adopt the Lorentz-type function:
\begin{equation}
f(u) = \frac{1}{1 + u^2},
\label{eq:lorentz}
\end{equation}
whose first-order derivative is:
\begin{equation}
f'(u) = \frac{-2u}{(1 + u^2)^2},
\label{eq:first_derivative}
\end{equation}
and second-order derivative is:
\begin{equation}
f''(u) = \frac{-2 + 6u^2}{(1 + u^2)^3},
\label{eq:second_derivative}
\end{equation}
We then construct the feature set:
\begin{equation}
\mathbf{z}_{ij} = \left[f(u_{ij}),\; f'(u_{ij}),\; f''(u_{ij})\right],
\label{eq:feature_set}
\end{equation}
which is used as the input to the mapping function.
From a functional perspective, $f(u)$ captures the overall decay pattern of relative distances, while $f'(u)$ characterizes the local variation trend and encodes directional information. 
The second-order derivative $f''(u)$ further captures curvature properties, enabling the model to represent nonlinear positional structures.

By jointly utilizing the function value and its derivatives, the proposed method constructs a set of complementary functional features that enhance the representation capacity across multiple aspects, including magnitude, variation, and curvature. 
It is worth noting that the derivatives are not introduced to encode specific physical meanings, but rather to enrich the function space and improve modeling flexibility.
Finally, the feature vector $\mathbf{z}_{ij}$ is fed into a lightweight multi-layer perceptron (MLP) with a structure of $3 \rightarrow 16 \rightarrow 1$ to generate the relative positional bias $B_{i,j}$. 
Specifically, the mapping function is defined as:
\begin{equation}
g_\theta(\mathbf{z}) = W_2 \, \sigma(W_1 \mathbf{z} + b_1) + b_2,
\label{eq:mlp_mapping}
\end{equation}
where $W_1 \in \mathbb{R}^{h \times 3}$, $W_2 \in \mathbb{R}^{1 \times h}$, $b_1 \in \mathbb{R}^{h}$, and $b_2 \in \mathbb{R}$ are learnable parameters, and $\sigma(\cdot)$ denotes the GELU activation function. 
The resulting bias $B_{i,j}$ is consistent with the definition in Eq.~(\ref{eq:relative_bias}) and is added to the attention logits in Eq.~(\ref{eq:attention_bias}), enabling the model to effectively capture relative positional relationships among tokens.

From a modeling perspective, the proposed method can be viewed as a lightweight functional basis expansion. 
Compared with purely hand-crafted positional functions, the proposed approach retains structural priors while allowing the mapping to be learned from data, which is more consistent with the principles of deep learning. 
Moreover, due to the low-dimensional input and compact MLP design, the method maintains a favorable trade-off between expressiveness and computational efficiency.
The overall computation procedure of \textbf{DFRPE} is summarized in Algorithm~\ref{alg:dfrpe}.

\section{Experiments}
\label{sec:experiment}
\subsection{Experimental Setup}
\subsubsection{Dataset}
The VoiceBank-DEMAND dataset~\cite{valentinibotinhao16_interspeech} was used in this study. This dataset consists of clean speech from the Voice Bank corpus~\cite{veaux2013voice} mixed with noise recordings from the DEMAND database~\cite{thiemann2013diverse}. The training set contains speech from 28 speakers and includes ten types of noise at four signal-to-noise ratio (SNR) levels: 0, 5, 10, and 15 dB. The official test set contains speech from two unseen speakers and five unseen noise types at SNR levels of 2.5, 7.5, 12.5, and 17.5 dB.
In our experiments, all speech signals were downsampled to 16 kHz before being input to the model. The original training portion of the VoiceBank-DEMAND dataset was divided into training, validation, and seen test subsets with a ratio of 8:1:1. As a result, 9252 utterances were used for training, 1150 utterances were used for validation, and 1170 utterances were used as the seen test set. The official test set was used as the unseen test set to evaluate the generalization performance of the proposed model under speaker- and noise-unseen conditions.

\subsubsection{Target Objective Metrics}

To evaluate the flexibility of the proposed framework, \textbf{NIQIA} was trained to predict multiple objective speech assessment metrics. The target metrics include both speech intelligibility-related metrics and speech quality-related metrics. Specifically, STOI, ESTOI, and HASPI were used as intelligibility-related targets, while PESQ, VISQOL, and HASQI were used as quality-related targets.
For each target metric, the corresponding objective score was pre-computed for each speech sample and used as the ground-truth label during training. These labels were calculated using the corresponding reference-based objective metric, where the clean speech signal was used as the reference and the degraded speech signal was used as the evaluated signal. For hearing-loss-related metrics such as HASPI and HASQI, listener audiograms were additionally required when computing the target labels. The audiogram settings used in this study are described in the following subsection.

It should be noted that \textbf{NIQIA} was not trained as a multi-task model. Instead, for each target objective metric, an independent model was trained using the same network architecture and training procedure, with only the ground-truth metric label changed. This setting allows us to evaluate whether the proposed framework can be flexibly adapted to different speech quality and intelligibility assessment targets.

\subsubsection{Audiogram Settings}

To incorporate listener-specific hearing characteristics, audiograms were used as auxiliary inputs to NIQIA. In this study, we used the 15 official audiograms provided in the second Clarity Prediction Challenge (CPC2)~\cite{barker20242nd}. 

\begin{figure}[!t]
\centering
\includegraphics[width=\columnwidth]{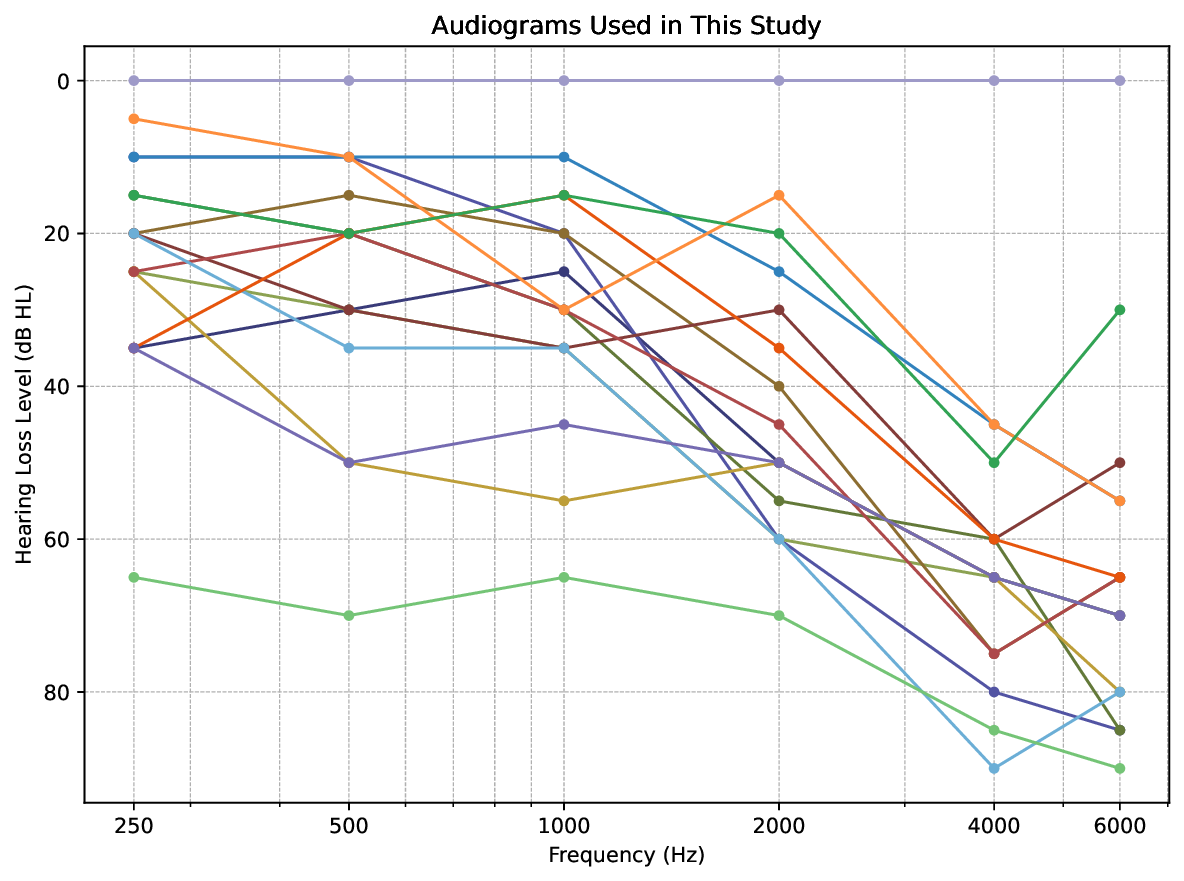}
\caption{Audiograms used in this study. Fifteen audiograms selected from CPC2~\cite{barker20242nd} cover three hearing loss categories (mild, moderate, and moderately severe). An additional normal-hearing (NH) audiogram with thresholds of 0 dB HL at all six frequencies is also included.}
\label{fig:audiogram_example}
\end{figure}

The six-dimensional audiogram vector was used both for computing the HASPI and HASQI target labels and as the audiogram input to NIQIA. The six-dimensional audiogram representation is illustrated in Fig.~\ref{fig:audiogram_example}.
In addition to the 15 CPC2 hearing-impaired listener audiograms, a normal-hearing (NH) audiogram was also included, where all hearing loss levels were set to 0 dB HL. As a result, 16 audiogram conditions were used in total. For HASPI and HASQI, each clean--noisy speech pair was combined with all 16 audiogram conditions, resulting in 148032 training samples, 18400 validation samples, and 18720 seen test samples. The official VoiceBank-DEMAND test set was processed in the same manner and used as the unseen test set, resulting in 13184 unseen test samples.

For objective metrics that do not require listener-specific hearing information, including STOI, ESTOI, PESQ, and VISQOL, audiograms were not used for label computation. However, because \textbf{NIQIA} adopts a unified input structure, an audiogram vector was still provided to the model. In these cases, the NH audiogram was used as the auxiliary input, corresponding to a zero-valued hearing loss vector.

\subsubsection{Training and Evaluation Settings}

\textbf{NIQIA} was trained using the AdamW\cite{loshchilov2017decoupled} optimizer with a learning rate of $1 \times 10^{-4}$. The mean squared error (MSE) loss was used as the training objective. For each target objective metric, an independent model was trained using the same network architecture and training procedure, with only the ground-truth metric label changed. 

The prediction performance was evaluated using root mean squared error (RMSE), linear correlation coefficient (LCC), and Spearman's rank correlation coefficient (SRCC). RMSE measures the average prediction error between the predicted and ground-truth target metric scores, where a lower value indicates better prediction accuracy. LCC evaluates the linear correlation between the predicted and ground-truth scores, while SRCC measures the monotonic rank correlation between them. Higher LCC and SRCC values indicate stronger agreement between the predicted scores and the corresponding ground-truth objective metric scores. 

All experiments were conducted on a workstation equipped with an NVIDIA GeForce RTX 5080 GPU with 16 GB of memory and an AMD Ryzen 7 9700X CPU.

%
%
%
%
%
\subsection{Results and Discussion}
\begin{table*}[!t]
\caption{Overall Performance and Ablation Results of \textbf{NIQIA} on the Seen and Unseen Test Sets\label{tab:overall_ablation}}
\centering
\begin{tabular}{|c||c||ccc||ccc|}
\hline
\multirow{2}{*}{Metric} 
& \multirow{2}{*}{Module} 
& \multicolumn{3}{c||}{Seen} 
& \multicolumn{3}{c|}{Unseen} \\
\cline{3-8}
& 
& RMSE$\downarrow$ 
& LCC$\uparrow$ 
& SRCC$\uparrow$ 
& RMSE$\downarrow$ 
& LCC$\uparrow$ 
& SRCC$\uparrow$ \\
\hline

\multirow{3}{*}{STOI}
& \textbf{NIQIA}
& \textbf{0.0416} & \textbf{0.9260} & \textbf{0.9296}
& \textbf{0.0390} & \textbf{0.8427} & \textbf{0.8010} \\
& w/o Attention Pooling
& 0.0426 & 0.9202 & 0.9223
& 0.0391 & 0.8393 & 0.7987 \\
& w/o Transformer Encoder
& 0.0607 & 0.8372 & 0.8514
& 0.0645 & 0.7393 & 0.7132 \\
\hline

\multirow{3}{*}{ESTOI}
& \textbf{NIQIA}
& \textbf{0.0494} & \textbf{0.9652} & \textbf{0.9674}
& \textbf{0.0537} & \textbf{0.9336} & \textbf{0.9161} \\
& w/o Attention Pooling
& 0.0532 & 0.9603 & 0.9628
& 0.0579 & 0.9248 & 0.9067 \\
& w/o Transformer Encoder
& 0.0897 & 0.8899 & 0.9023
& 0.0902 & 0.8285 & 0.8101 \\
\hline

\multirow{3}{*}{HASPI}
& \textbf{NIQIA}
& \textbf{0.0900} & \textbf{0.9616} & \textbf{0.9472}
& 0.1243 & 0.9211 & 0.8276 \\
& w/o Attention Pooling
& 0.0970 & 0.9576 & 0.9401
& 0.1242 & \textbf{0.9242} & \textbf{0.8357} \\
& w/o Transformer Encoder
& 0.1237 & 0.9271 & 0.8926
& \textbf{0.1232} & 0.9240 & 0.8129 \\
\hline

\multirow{3}{*}{PESQ-NB}
& \textbf{NIQIA}
& \textbf{0.1742} & \textbf{0.9740} & \textbf{0.9629}
& \textbf{0.2271} & \textbf{0.9518} & \textbf{0.9549} \\
& w/o Attention Pooling
& 0.1932 & 0.9674 & 0.9561
& 0.2907 & 0.9275 & 0.9356 \\
& w/o Transformer Encoder
& 0.2843 & 0.9377 & 0.9207
& 0.3595 & 0.8921 & 0.9078 \\
\hline

\multirow{3}{*}{PESQ-WB}
& \textbf{NIQIA}
& \textbf{0.1964} & \textbf{0.9145} & 0.8979
& \textbf{0.3425} & \textbf{0.8915} & \textbf{0.9046} \\
& w/o Attention Pooling
& 0.2032 & 0.9104 & \textbf{0.9005}
& 0.4039 & 0.8444 & 0.8624 \\
& w/o Transformer Encoder
& 0.2374 & 0.8816 & 0.8565
& 0.5235 & 0.8125 & 0.8365 \\
\hline

\multirow{3}{*}{HASQI}
& \textbf{NIQIA}
& \textbf{0.0231} & \textbf{0.9941} & \textbf{0.9923}
& \textbf{0.0263} & \textbf{0.9940} & \textbf{0.9900} \\
& w/o Attention Pooling
& 0.0290 & 0.9907 & 0.9873
& 0.0289 & 0.9923 & 0.9872 \\
& w/o Transformer Encoder
& 0.0486 & 0.9735 & 0.9667
& 0.0372 & 0.9874 & 0.9794 \\
\hline

\multirow{3}{*}{VISQOL-S}
& \textbf{NIQIA}
& 0.2532 & 0.9546 & 0.7715
& \textbf{0.6668} & \textbf{0.7216} & \textbf{0.7632} \\
& w/o Attention Pooling
& \textbf{0.2482} & \textbf{0.9573} & \textbf{0.7834}
& 0.7190 & 0.6626 & 0.7597 \\
& w/o Transformer Encoder
& 0.3234 & 0.9350 & 0.7439
& 1.2742 & 0.6993 & 0.7334 \\
\hline

\multirow{3}{*}{VISQOL-A}
& \textbf{NIQIA}
& \textbf{0.2419} & \textbf{0.9573} & \textbf{0.9469}
& \textbf{0.4196} & \textbf{0.9021} & \textbf{0.9019} \\
& w/o Attention Pooling
& 0.2482 & 0.9483 & 0.9362
& 0.5061 & 0.8532 & 0.8492 \\
& w/o Transformer Encoder
& 0.3348 & 0.9153 & 0.9148
& 0.5134 & 0.8221 & 0.8164 \\
\hline

\end{tabular}
\end{table*}
\subsubsection{Overall Performance and Ablation Study}

To evaluate the effectiveness of the proposed \textbf{NIQIA} model, we first conducted an overall performance evaluation and ablation study on both the seen and unseen test sets. The full \textbf{NIQIA} model was compared with two ablated variants: one without Attention Pooling and one without the Transformer encoder. The variant without Attention Pooling was used to examine the contribution of adaptive utterance-level aggregation, while the variant without the Transformer encoder was used to evaluate the importance of temporal context modeling.

Table~\ref{tab:overall_ablation} shows the results in terms of RMSE, LCC, and SRCC. Overall, \textbf{NIQIA} achieved strong prediction performance across both speech intelligibility and speech quality metrics. For intelligibility-related metrics, \textbf{NIQIA} obtained high correlation scores on STOI, ESTOI, and HASPI. 
For speech quality-related metrics, \textbf{NIQIA} also showed strong prediction performance. The model achieved high correlations for PESQ-NB, PESQ-WB, HASQI, VISQOL-Speech, and VISQOL-Audio. In particular, \textbf{NIQIA} obtained consistently high LCC and SRCC values for PESQ-NB, HASQI, and VISQOL-Audio on both the seen and unseen test sets, demonstrating its ability to handle different types of quality-related target metrics within the same overall framework.

The ablation results further demonstrate the effectiveness of the main components of \textbf{NIQIA}. In most cases, removing the Transformer encoder resulted in clear performance degradation, especially for STOI, ESTOI, PESQ-NB, PESQ-WB, HASQI, VISQOL-Speech, and VISQOL-Audio. This indicates that temporal context modeling plays an important role in non-intrusive speech quality and intelligibility assessment. Removing Attention Pooling also generally degraded the performance, suggesting that adaptive aggregation of frame-level representations is beneficial for utterance-level score prediction.
It should be noted that the full \textbf{NIQIA} model did not achieve the best result in every single evaluation item. For example, the model without Attention Pooling achieved slightly better results for HASPI on the unseen test set and for VISQOL-Speech on the seen test set. However, the differences were relatively small, and the full \textbf{NIQIA} model remained competitive. Moreover, \textbf{NIQIA} consistently outperformed the variant without the Transformer encoder in most cases, confirming the importance of the proposed attention-based temporal modeling structure. These results demonstrate that \textbf{NIQIA} is effective and robust for predicting multiple objective speech quality and intelligibility metrics under both seen and unseen conditions.
\subsubsection{Comparison of Activation Functions}
To further examine the effectiveness of the Maxout activation used in \textbf{NIQIA}, we compared it with several commonly used activation functions, including ReLU~\cite{nair2010rectified}, SiLU~\cite{elfwing2018sigmoid}, GELU~\cite{hendrycks2016gaussian}, PReLU~\cite{he2015delving}, and Leaky ReLU~\cite{maas2013rectifier}. The comparison was conducted using the same \textbf{NIQIA} architecture and training settings, with only the activation function in the convolutional blocks changed. Tables~\ref{tab:activation_intelligibility} and~\ref{tab:activation_quality} present the results for speech intelligibility and speech quality metrics, respectively. In the tables, LReLU denotes Leaky ReLU.

As shown in Table~\ref{tab:activation_intelligibility}, Maxout achieved the best performance for STOI and ESTOI on both the seen and unseen test sets. In particular, Maxout obtained the lowest RMSE and the highest LCC and SRCC for these two intelligibility metrics, indicating that it can effectively improve the prediction of speech intelligibility-related objective scores. For HASPI, Maxout achieved the best RMSE and SRCC on the seen test set, while PReLU obtained slightly better results on the unseen test set. Nevertheless, the performance gap between Maxout and PReLU was relatively small, and Maxout remained competitive.

Table~\ref{tab:activation_quality} shows the results for speech quality-related metrics. Maxout achieved consistently strong performance for PESQ-NB, HASQI, and VISQOL-Audio on both the seen and unseen test sets. For PESQ-WB and VISQOL-Speech, some alternative activation functions obtained slightly better correlation scores in certain cases, such as PReLU for PESQ-WB on the unseen test set and ReLU for VISQOL-Speech on the unseen test set. However, Maxout still achieved the best or highly competitive RMSE in these cases and maintained stable performance across different target metrics.

Overall, the results indicate that Maxout is an effective activation function for the convolutional feature extraction module in \textbf{NIQIA}. In the proposed model, the fused feature representation is fed into CNN layers to extract local time--frequency patterns and generate high-level feature representations. Unlike fixed activation functions such as ReLU, SiLU, and GELU, Maxout selects the maximum response among multiple linear transformations, allowing the activation function to adapt to the training data. This property can enhance the representation capability of the CNN module for nonlinear acoustic features. The activation function comparison therefore further validates the use of Maxout in the convolutional blocks of \textbf{NIQIA}.

\begin{table}[!t]
\caption{Comparison of Activation Functions for Speech Intelligibility Metrics\label{tab:activation_intelligibility}}
\centering
\resizebox{\columnwidth}{!}{
\begin{tabular}{|c||c||ccc||ccc|}
\hline
\multirow{2}{*}{Metric}
& \multirow{2}{*}{Act.}
& \multicolumn{3}{c||}{Seen}
& \multicolumn{3}{c|}{Unseen} \\
\cline{3-8}
&
& RMSE$\downarrow$
& LCC$\uparrow$
& SRCC$\uparrow$
& RMSE$\downarrow$
& LCC$\uparrow$
& SRCC$\uparrow$ \\
\hline

\multirow{6}{*}{STOI}
& \textbf{Maxout}
& \textbf{0.0416} & \textbf{0.9260} & \textbf{0.9296}
& \textbf{0.0390} & \textbf{0.8427} & \textbf{0.8010} \\
& ReLU
& 0.0465 & 0.9035 & 0.9131
& 0.0459 & 0.8218 & 0.7775 \\
& SiLU
& 0.0451 & 0.9139 & 0.9118
& 0.0426 & 0.8133 & 0.7679 \\
& GELU
& 0.0485 & 0.9004 & 0.8995
& 0.0428 & 0.8110 & 0.7650 \\
& PReLU
& 0.0440 & 0.9172 & 0.9183
& 0.0475 & 0.8279 & 0.7950 \\
& LReLU
& 0.0461 & 0.9071 & 0.9096
& 0.0421 & 0.8150 & 0.7749 \\
\hline

\multirow{6}{*}{ESTOI}
& \textbf{Maxout}
& \textbf{0.0494} & \textbf{0.9652} & \textbf{0.9674}
& \textbf{0.0537} & \textbf{0.9336} & \textbf{0.9161} \\
& ReLU
& 0.0559 & 0.9560 & 0.9587
& 0.0589 & 0.9219 & 0.8936 \\
& SiLU
& 0.0616 & 0.9515 & 0.9548
& 0.0642 & 0.9077 & 0.8817 \\
& GELU
& 0.0611 & 0.9490 & 0.9530
& 0.0627 & 0.9106 & 0.8860 \\
& PReLU
& 0.0560 & 0.9554 & 0.9580
& 0.0571 & 0.9246 & 0.9005 \\
& LReLU
& 0.0592 & 0.9522 & 0.9555
& 0.0599 & 0.9209 & 0.8975 \\
\hline

\multirow{6}{*}{HASPI}
& \textbf{Maxout}
& \textbf{0.0900} & 0.9616 & \textbf{0.9472}
& 0.1243 & 0.9211 & 0.8276 \\
& ReLU
& 0.0971 & 0.9564 & 0.9392
& 0.1205 & 0.9277 & 0.8317 \\
& SiLU
& 0.0923 & 0.9608 & 0.9466
& 0.1201 & 0.9268 & 0.8383 \\
& GELU
& 0.0927 & 0.9593 & 0.9429
& 0.1213 & 0.9255 & 0.8385 \\
& PReLU
& 0.0913 & \textbf{0.9617} & 0.9471
& \textbf{0.1183} & \textbf{0.9303} & \textbf{0.8430} \\
& LReLU
& 0.0921 & 0.9603 & 0.9450
& 0.1231 & 0.9237 & 0.8268 \\
\hline

\end{tabular}
}
\end{table}
\begin{table}[!t]
\caption{Comparison of Activation Functions for Speech Quality Metrics\label{tab:activation_quality}}
\centering
\resizebox{\columnwidth}{!}{
\begin{tabular}{|c||c||ccc||ccc|}
\hline
\multirow{2}{*}{Metric}
& \multirow{2}{*}{Act.}
& \multicolumn{3}{c||}{Seen}
& \multicolumn{3}{c|}{Unseen} \\
\cline{3-8}
&
& RMSE$\downarrow$
& LCC$\uparrow$
& SRCC$\uparrow$
& RMSE$\downarrow$
& LCC$\uparrow$
& SRCC$\uparrow$ \\
\hline

\multirow{6}{*}{PESQ-NB}
& \textbf{Maxout}
& \textbf{0.1742} & \textbf{0.9740} & \textbf{0.9629}
& \textbf{0.2271} & \textbf{0.9518} & \textbf{0.9549} \\
& ReLU
& 0.1831 & 0.9717 & 0.9610
& 0.2517 & 0.9413 & 0.9449 \\
& SiLU
& 0.2191 & 0.9595 & 0.9479
& 0.2685 & 0.9330 & 0.9400 \\
& GELU
& 0.2080 & 0.9622 & 0.9531
& 0.2743 & 0.9312 & 0.9328 \\
& PReLU
& 0.2026 & 0.9661 & 0.9554
& 0.2789 & 0.9311 & 0.9354 \\
& LReLU
& 0.2001 & 0.9651 & 0.9556
& 0.2452 & 0.9468 & 0.9452 \\
\hline

\multirow{6}{*}{PESQ-WB}
& \textbf{Maxout}
& \textbf{0.1964} & \textbf{0.9145} & 0.8979
& \textbf{0.3425} & 0.8915 & \textbf{0.9046} \\
& ReLU
& 0.2057 & 0.9054 & 0.8872
& 0.3830 & 0.8661 & 0.8845 \\
& SiLU
& 0.2156 & 0.8907 & 0.8748
& 0.4429 & 0.8421 & 0.8739 \\
& GELU
& 0.2353 & 0.8701 & 0.8834
& 0.5067 & 0.7516 & 0.7967 \\
& PReLU
& 0.2080 & 0.9015 & 0.8914
& 0.3636 & \textbf{0.8972} & 0.9029 \\
& LReLU
& 0.2186 & 0.8904 & \textbf{0.8980}
& 0.4927 & 0.7706 & 0.8486 \\
\hline

\multirow{6}{*}{HASQI}
& \textbf{Maxout}
& \textbf{0.0231} & \textbf{0.9941} & \textbf{0.9923}
& \textbf{0.0263} & \textbf{0.9940} & \textbf{0.9900} \\
& ReLU
& 0.0276 & 0.9918 & 0.9889
& 0.0268 & 0.9936 & 0.9891 \\
& SiLU
& 0.0254 & 0.9930 & 0.9907
& \textbf{0.0263} & 0.9937 & 0.9896 \\
& GELU
& 0.0262 & 0.9930 & 0.9906
& 0.0273 & 0.9939 & 0.9895 \\
& PReLU
& 0.0269 & 0.9924 & 0.9901
& 0.0265 & 0.9939 & 0.9898 \\
& LReLU
& 0.0265 & 0.9924 & 0.9898
& 0.0267 & 0.9936 & 0.9891 \\
\hline

\multirow{6}{*}{VISQOL-S}
& \textbf{Maxout}
& \textbf{0.2532} & \textbf{0.9546} & 0.7715
& \textbf{0.6668} & 0.7216 & 0.7632 \\
& ReLU
& 0.2684 & 0.9514 & 0.7554
& 0.6768 & \textbf{0.7423} & \textbf{0.7787} \\
& SiLU
& 0.2758 & 0.9466 & 0.7587
& 0.7604 & 0.6205 & 0.7276 \\
& GELU
& 0.2989 & 0.9426 & 0.7609
& 0.8485 & 0.5145 & 0.7048 \\
& PReLU
& 0.2699 & 0.9503 & 0.7524
& 0.7621 & 0.6770 & 0.7508 \\
& LReLU
& 0.2612 & 0.9536 & \textbf{0.7792}
& 0.7307 & 0.6753 & 0.7464 \\
\hline

\multirow{6}{*}{VISQOL-A}
& \textbf{Maxout}
& \textbf{0.2419} & \textbf{0.9573} & \textbf{0.9469}
& \textbf{0.4196} & \textbf{0.9021} & \textbf{0.9019} \\
& ReLU
& 0.2777 & 0.9429 & 0.9305
& 0.6035 & 0.7610 & 0.7502 \\
& SiLU
& 0.3332 & 0.9166 & 0.9024
& 0.7318 & 0.5838 & 0.5691 \\
& GELU
& 0.3320 & 0.9185 & 0.9059
& 0.8915 & 0.3244 & 0.3251 \\
& PReLU
& 0.3166 & 0.9267 & 0.9165
& 0.7457 & 0.5366 & 0.5173 \\
& LReLU
& 0.3046 & 0.9387 & 0.9294
& 0.6363 & 0.6839 & 0.6573 \\
\hline

\end{tabular}
}
\end{table}
\subsubsection{Comparison With Existing Non-Intrusive Models}

To evaluate the generality of the proposed \textbf{NIQIA} framework, we compared it with several existing non-intrusive speech assessment models on both the seen and unseen test sets. Specifically, \textbf{NIQIA} was compared with STOI-Net~\cite{9306495}, MOSA-Net~\cite{9905733}, MOSA-Net+~\cite{zezario2024study}, Quality-Net~\cite{Fu2018QualityNetAE}, and HASA-Net~\cite{9687972}. Table~\ref{tab:comparison_all} shows the comparison results for intelligibility-related and quality-related objective metrics.

For STOI and ESTOI prediction, \textbf{NIQIA} achieved the best performance on the seen and unseen test sets. Compared with STOI-Net, MOSA-Net, and MOSA-Net+, \textbf{NIQIA} obtained lower RMSE and higher LCC and SRCC in all evaluation conditions. In particular, on the unseen test set, \textbf{NIQIA} showed clear improvements over the existing models, indicating better generalization ability under speaker- and noise-unseen conditions.
For PESQ-NB, MOSA-Net achieved slightly better performance than \textbf{NIQIA}, especially on the unseen test set. However, \textbf{NIQIA} still obtained competitive results and clearly outperformed MOSA-Net+ and Quality-Net. For PESQ-WB, \textbf{NIQIA} achieved the best performance on the seen test set and obtained the highest SRCC on the unseen test set. Although MOSA-Net showed slightly better RMSE and LCC on the unseen test set, the differences between \textbf{NIQIA} and MOSA-Net were small, and \textbf{NIQIA} remained highly competitive. It should also be noted that MOSA-Net and MOSA-Net+ use SSL-based speech representations as input features, whereas the proposed \textbf{NIQIA} in this experiment does not rely on SSL features. Despite this difference, \textbf{NIQIA} achieved comparable or better performance than these models on several metrics, especially under the unseen test condition. This indicates the potential of the proposed architecture to extract effective representations from conventional acoustic features and audiogram information without depending on SSL-based inputs.
For HASQI and HASPI prediction, \textbf{NIQIA} substantially outperformed HASA-Net for both metrics on the seen and unseen test sets. This result suggests that \textbf{NIQIA} can effectively incorporate audiogram information and predict hearing-loss-related objective metrics.
For VISQOL-Speech and VISQOL-Audio prediction, it should be noted that, to the best of our knowledge, there are relatively few non-intrusive models specifically designed for predicting VISQOL. Previous work has investigated the use of neural network architectures, including Quality-Net, for non-intrusive VISQOL prediction~\cite{schill2024comparing}. Therefore, we used Quality-Net as the comparison model for VISQOL prediction in this study. For VISQOL-Speech, \textbf{NIQIA} achieved better performance than Quality-Net on both the seen and unseen test sets. Specifically, \textbf{NIQIA} obtained lower RMSE and higher LCC and SRCC, indicating that the proposed model can more accurately predict VISQOL-Speech scores. For VISQOL-Audio, \textbf{NIQIA} also outperformed Quality-Net in all evaluation metrics on both test sets. In particular, the improvement on the unseen test set was clear, suggesting that \textbf{NIQIA} has stronger generalization ability for VISQOL-Audio prediction.

Overall, the results demonstrate that \textbf{NIQIA} achieves strong and stable performance across different objective metrics, including intelligibility-related metrics, quality-related metrics, and hearing-loss-related metrics. Although \textbf{NIQIA} does not achieve the best result in every single case, it consistently provides competitive or superior performance across both seen and unseen test sets. These results support the effectiveness of \textbf{NIQIA} as a general non-intrusive framework for speech quality and intelligibility assessment.

\begin{table*}[!t]
	\caption{Comparison of NIQIA With Existing Non-Intrusive Models
		for Speech Quality and Intelligibility Assessment}
	\label{tab:comparison_all}
	\centering
	
	\setlength{\tabcolsep}{5pt}
	\renewcommand{\arraystretch}{0.95}
	
	\begin{tabular}{|c||c||ccc||ccc|}
		\hline
		\multirow{2}{*}{Metric}
		& \multirow{2}{*}{Model}
		& \multicolumn{3}{c||}{Seen}
		& \multicolumn{3}{c|}{Unseen} \\
		\cline{3-8}
		&
		& RMSE$\downarrow$
		& LCC$\uparrow$
		& SRCC$\uparrow$
		& RMSE$\downarrow$
		& LCC$\uparrow$
		& SRCC$\uparrow$ \\
		\hline
		
		\multirow{4}{*}{STOI}
		& \textbf{NIQIA}
		& \textbf{0.0416} & \textbf{0.9260} & \textbf{0.9296}
		& \textbf{0.0390} & \textbf{0.8427} & \textbf{0.8010} \\
		& STOI-Net
		& 0.0444 & 0.9120 & 0.9153
		& 0.2149 & 0.5275 & 0.5331 \\
		& MOSA-Net
		& 0.0454 & 0.9096 & 0.9012
		& 0.0729 & 0.7631 & 0.7164 \\
		& MOSA-Net+
		& 0.0637 & 0.8961 & 0.8942
		& 0.0777 & 0.7941 & 0.7467 \\
		\hline
		
		\multirow{4}{*}{ESTOI}
		& \textbf{NIQIA}
		& \textbf{0.0494} & \textbf{0.9652} & \textbf{0.9674}
		& \textbf{0.0537} & \textbf{0.9336} & \textbf{0.9161} \\
		& STOI-Net
		& 0.0539 & 0.9604 & 0.9613
		& 0.1046 & 0.7888 & 0.7629 \\
		& MOSA-Net
		& 0.0497 & 0.9643 & 0.9670
		& 0.1381 & 0.7833 & 0.7814 \\
		& MOSA-Net+
		& 0.0643 & 0.9490 & 0.9558
		& 0.0753 & 0.9208 & 0.8986 \\
		\hline
		
		\multirow{4}{*}{PESQ-NB}
		& \textbf{NIQIA}
		& 0.1742 & \textbf{0.9740} & 0.9629
		& 0.2271 & 0.9518 & 0.9549 \\
		& MOSA-Net
		& \textbf{0.1736} & 0.9737 & \textbf{0.9636}
		& \textbf{0.1909} & \textbf{0.9641} & \textbf{0.9666} \\
		& MOSA-Net+
		& 0.3168 & 0.9426 & 0.9443
		& 0.4528 & 0.9144 & 0.9149 \\
		& Quality-Net
		& 0.2821 & 0.9334 & 0.9296
		& 0.3407 & 0.8788 & 0.8767 \\
		\hline
		
		\multirow{4}{*}{PESQ-WB}
		& \textbf{NIQIA}
		& \textbf{0.1964} & \textbf{0.9145} & \textbf{0.8979}
		& 0.3425 & 0.8915 & \textbf{0.9046} \\
		& MOSA-Net
		& 0.2102 & 0.8966 & 0.8869
		& \textbf{0.3395} & \textbf{0.9023} & 0.8990 \\
		& MOSA-Net+
		& 0.2289 & 0.8807 & 0.8654
		& 0.4305 & 0.8454 & 0.8518 \\
		& Quality-Net
		& 0.2620 & 0.8428 & 0.8477
		& 0.6196 & 0.7509 & 0.8039 \\
		\hline
		
		\multirow{2}{*}{HASQI}
		& \textbf{NIQIA}
		& \textbf{0.0231} & \textbf{0.9941} & \textbf{0.9923}
		& \textbf{0.0263} & \textbf{0.9940} & \textbf{0.9900} \\
		& HASA-Net
		& 0.0560 & 0.9692 & 0.9624
		& 0.0574 & 0.9768 & 0.9666 \\
		\hline
		
		\multirow{2}{*}{HASPI}
		& \textbf{NIQIA}
		& \textbf{0.0900} & \textbf{0.9616} & \textbf{0.9472}
		& \textbf{0.1243} & \textbf{0.9211} & \textbf{0.8276} \\
		& HASA-Net
		& 0.1449 & 0.8969 & 0.8470
		& 0.1313 & 0.9108 & 0.7912 \\
		\hline
		
		\multirow{2}{*}{VISQOL-S}
		& \textbf{NIQIA}
		& \textbf{0.2532} & \textbf{0.9546} & \textbf{0.7715}
		& \textbf{0.6668} & \textbf{0.7216} & \textbf{0.7632} \\
		& Quality-Net
		& 0.3789 & 0.8956 & 0.7374
		& 0.6744 & 0.7053 & 0.7368 \\
		\hline
		
		\multirow{2}{*}{VISQOL-A}
		& \textbf{NIQIA}
		& \textbf{0.2419} & \textbf{0.9573} & \textbf{0.9469}
		& \textbf{0.4196} & \textbf{0.9021} & \textbf{0.9019} \\
		& Quality-Net
		& 0.3576 & 0.9045 & 0.8960
		& 0.4407 & 0.8419 & 0.8435 \\
		\hline
		
	\end{tabular}
\end{table*}

\begin{figure*}[!t]
	\centering
	\includegraphics[width=0.9\textwidth]{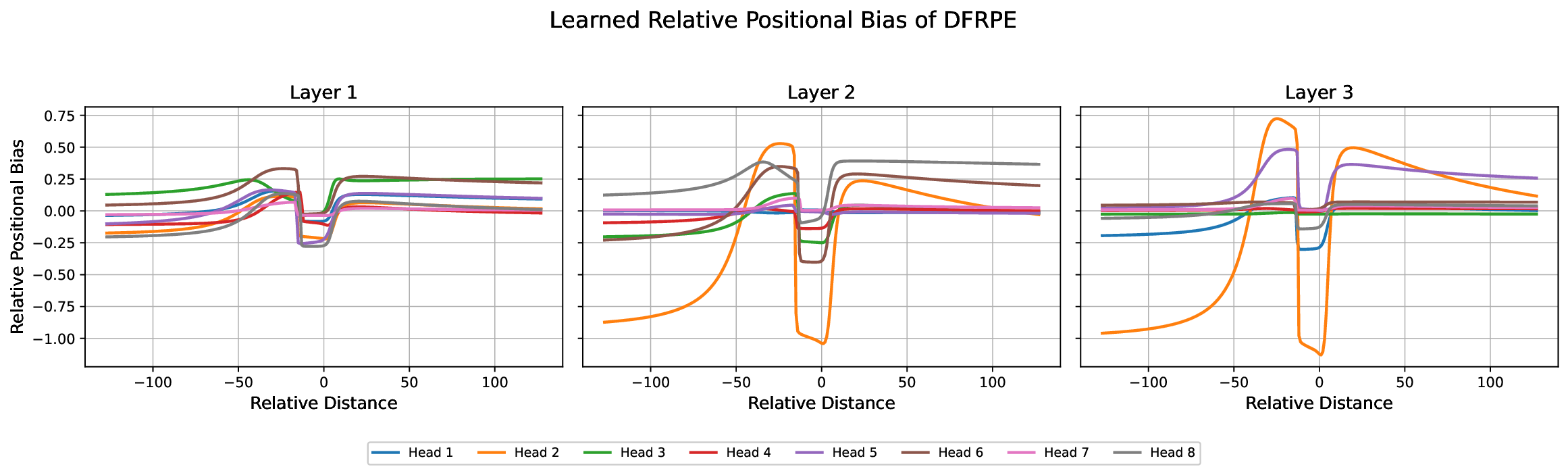}
	\caption{Visualization of the learned relative positional bias of \textbf{DFRPE} for ESTOI prediction. Each curve represents one attention head, and each subfigure corresponds to one Transformer encoder layer. The horizontal axis indicates the relative distance between the query and key positions, while the vertical axis indicates the learned bias value added to the attention logits.}
	\label{fig:dfrpe_bias_estoi}
\end{figure*}

\begin{figure}[!t]
	\centering
	\includegraphics[width=0.8\columnwidth]{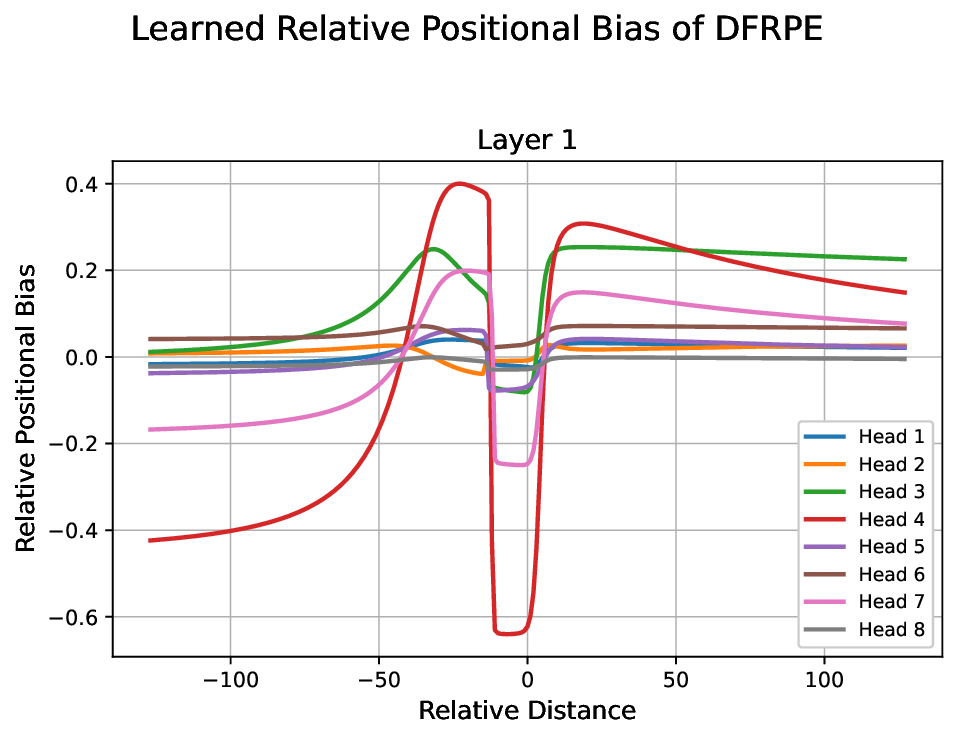}
	\caption{Visualization of the learned relative positional bias of DFRPE for VISQOL-Audio prediction. Each curve represents one attention head. The horizontal axis indicates the relative distance between the query and key positions, while the vertical axis indicates the learned bias value added to the attention logits.}
	\label{fig:dfrpe_bias_visqol_audio}
\end{figure}

\begin{table*}[!t]
	\caption{Comparison of Positional Encoding Methods Across
		Speech Quality and Intelligibility Metrics}
	\label{tab:pe_comparison_all}
	\centering
	\footnotesize
	\setlength{\tabcolsep}{2.5pt}
	\renewcommand{\arraystretch}{0.95}
	
	\begin{tabular}{|l||ccc|ccc||ccc|ccc|}
		\hline
		\multirow{2}{*}{Method}
		& \multicolumn{3}{c|}{Seen}
		& \multicolumn{3}{c||}{Unseen}
		& \multicolumn{3}{c|}{Seen}
		& \multicolumn{3}{c|}{Unseen} \\
		\cline{2-13}
		& RMSE$\downarrow$ & LCC$\uparrow$ & SRCC$\uparrow$
		& RMSE$\downarrow$ & LCC$\uparrow$ & SRCC$\uparrow$
		& RMSE$\downarrow$ & LCC$\uparrow$ & SRCC$\uparrow$
		& RMSE$\downarrow$ & LCC$\uparrow$ & SRCC$\uparrow$ \\
		\hline
		
		\multicolumn{1}{|c||}{}
		& \multicolumn{6}{c||}{\textbf{STOI}}
		& \multicolumn{6}{c|}{\textbf{PESQ-NB}} \\
		\hline
		
		\textbf{DFRPE}
		& 0.0416 & \textbf{0.9260} & \textbf{0.9296}
		& 0.0390 & 0.8427 & 0.8010
		& \textbf{0.1742} & \textbf{0.9740} & \textbf{0.9629}
		& 0.2271 & 0.9518 & 0.9549 \\
		
		Sinusoidal PE
		& \textbf{0.0411} & 0.9252 & 0.9265
		& 0.0452 & 0.8152 & 0.7938
		& 0.1872 & 0.9694 & 0.9560
		& 0.2309 & 0.9523 & 0.9548 \\
		
		RoPE
		& 0.0416 & 0.9237 & 0.9257
		& 0.0421 & \textbf{0.8431} & \textbf{0.8174}
		& 0.1819 & 0.9711 & 0.9590
		& \textbf{0.2250} & \textbf{0.9556} & \textbf{0.9562} \\
		
		T5 Relative PB
		& 0.0455 & 0.9118 & 0.9157
		& 0.0409 & 0.8299 & 0.7858
		& 0.1914 & 0.9684 & 0.9576
		& 0.2747 & 0.9476 & 0.9507 \\
		
		ALiBi
		& 0.0417 & 0.9237 & 0.9255
		& 0.0431 & 0.8237 & 0.7982
		& 0.1948 & 0.9698 & 0.9587
		& 0.2569 & 0.9472 & 0.9514 \\
		
		KERPLE-log
		& 0.0432 & 0.9174 & 0.9225
		& \textbf{0.0387} & 0.8426 & 0.8032
		& 0.1842 & 0.9703 & 0.9580
		& 0.2604 & 0.9382 & 0.9414 \\
		
		KERPLE-power
		& 0.0443 & 0.9139 & 0.9192
		& 0.0401 & 0.8385 & 0.7987
		& 0.1950 & 0.9667 & 0.9549
		& 0.2544 & 0.9369 & 0.9433 \\
		
		Sandwich
		& 0.0440 & 0.9141 & 0.9181
		& 0.0405 & 0.8341 & 0.7967
		& 0.1904 & 0.9683 & 0.9543
		& 0.2279 & 0.9496 & 0.9530 \\
		\hline
		
		\multicolumn{1}{|c||}{}
		& \multicolumn{6}{c||}{\textbf{ESTOI}}
		& \multicolumn{6}{c|}{\textbf{PESQ-WB}} \\
		\hline
		
		\textbf{DFRPE}
		& \textbf{0.0494} & \textbf{0.9652} & \textbf{0.9674}
		& \textbf{0.0537} & \textbf{0.9336} & \textbf{0.9161}
		& 0.1964 & 0.9145 & 0.8979
		& 0.3425 & 0.8915 & 0.9046 \\
		
		Sinusoidal PE
		& 0.0560 & 0.9561 & 0.9583
		& 0.0596 & 0.9229 & 0.9079
		& \textbf{0.1933} & \textbf{0.9149} & 0.9054
		& \textbf{0.3339} & \textbf{0.9019} & 0.9024 \\
		
		RoPE
		& 0.0523 & 0.9614 & 0.9631
		& 0.0568 & 0.9258 & 0.9083
		& 0.1953 & 0.9115 & \textbf{0.9117}
		& 0.3370 & 0.8939 & 0.9034 \\
		
		T5 Relative PB
		& 0.0627 & 0.9492 & 0.9525
		& 0.0646 & 0.9118 & 0.8965
		& 0.2029 & 0.9127 & 0.9099
		& 0.3729 & 0.9004 & \textbf{0.9084} \\
		
		ALiBi
		& 0.0559 & 0.9570 & 0.9584
		& 0.0594 & 0.9190 & 0.8995
		& 0.2066 & 0.9015 & 0.8971
		& 0.3635 & 0.8805 & 0.8972 \\
		
		KERPLE-log
		& 0.0559 & 0.9557 & 0.9559
		& 0.0596 & 0.9237 & 0.9006
		& 0.2127 & 0.9050 & 0.9012
		& 0.3495 & 0.8980 & 0.8985 \\
		
		KERPLE-power
		& 0.0558 & 0.9578 & 0.9600
		& 0.0581 & 0.9235 & 0.9013
		& 0.1982 & 0.9095 & 0.8992
		& 0.3356 & 0.8971 & 0.8958 \\
		
		Sandwich
		& 0.0552 & 0.9558 & 0.9567
		& 0.0628 & 0.9090 & 0.8877
		& 0.2031 & 0.9035 & 0.9012
		& 0.3406 & 0.8923 & 0.9001 \\
		\hline
		
		\multicolumn{1}{|c||}{}
		& \multicolumn{6}{c||}{\textbf{HASPI}}
		& \multicolumn{6}{c|}{\textbf{VISQOL-S}} \\
		\hline
		
		\textbf{DFRPE}
		& \textbf{0.0900} & \textbf{0.9616} & \textbf{0.9472}
		& 0.1243 & 0.9211 & 0.8276
		& 0.2532 & 0.9546 & 0.7715
		& 0.6668 & 0.7216 & 0.7632 \\
		
		Sinusoidal PE
		& 0.0946 & 0.9588 & 0.9432
		& 0.1200 & \textbf{0.9287} & 0.8443
		& 0.2599 & 0.9532 & 0.7763
		& 0.6474 & 0.7479 & \textbf{0.8118} \\
		
		RoPE
		& 0.0950 & 0.9573 & 0.9400
		& \textbf{0.1195} & 0.9264 & \textbf{0.8446}
		& 0.2533 & 0.9545 & \textbf{0.7962}
		& 0.6480 & 0.7499 & 0.7914 \\
		
		T5 Relative PB
		& 0.0926 & 0.9597 & 0.9444
		& 0.1220 & 0.9244 & 0.8401
		& 0.2559 & 0.9538 & 0.7663
		& 0.7000 & 0.7042 & 0.7684 \\
		
		ALiBi
		& 0.0948 & 0.9575 & 0.9422
		& 0.1232 & 0.9221 & 0.8362
		& 0.2499 & \textbf{0.9568} & 0.7787
		& \textbf{0.6212} & 0.7574 & 0.7996 \\
		
		KERPLE-log
		& 0.0956 & 0.9569 & 0.9386
		& 0.1251 & 0.9227 & 0.8386
		& \textbf{0.2493} & 0.9559 & 0.7804
		& 0.6649 & \textbf{0.7638} & 0.7894 \\
		
		KERPLE-power
		& 0.0952 & 0.9577 & 0.9408
		& 0.1249 & 0.9227 & 0.8325
		& 0.2521 & \textbf{0.9568} & 0.7876
		& 0.6244 & 0.7516 & 0.7935 \\
		
		Sandwich
		& 0.0994 & 0.9532 & 0.9328
		& 0.1275 & 0.9198 & 0.8293
		& 0.2610 & 0.9521 & 0.7658
		& 0.6857 & 0.7218 & 0.7806 \\
		\hline
		
		\multicolumn{1}{|c||}{}
		& \multicolumn{6}{c||}{\textbf{HASQI}}
		& \multicolumn{6}{c|}{\textbf{VISQOL-A}} \\
		\hline
		
		\textbf{DFRPE}
		& \textbf{0.0231} & \textbf{0.9941} & \textbf{0.9923}
		& \textbf{0.0263} & \textbf{0.9940} & \textbf{0.9900}
		& \textbf{0.2419} & \textbf{0.9573} & \textbf{0.9469}
		& \textbf{0.4196} & \textbf{0.9021} & \textbf{0.9019} \\
		
		Sinusoidal PE
		& 0.0309 & 0.9904 & 0.9872
		& 0.0295 & 0.9930 & 0.9887
		& 0.2822 & 0.9447 & 0.9370
		& 0.6941 & 0.6831 & 0.6558 \\
		
		RoPE
		& 0.0296 & 0.9915 & 0.9888
		& 0.0297 & 0.9934 & 0.9897
		& 0.2737 & 0.9454 & 0.9373
		& 0.5544 & 0.7616 & 0.7498 \\
		
		T5 Relative PB
		& 0.0304 & 0.9903 & 0.9878
		& 0.0313 & 0.9922 & 0.9885
		& 0.2541 & 0.9524 & 0.9429
		& 0.4574 & 0.8815 & 0.8767 \\
		
		ALiBi
		& 0.0309 & 0.9906 & 0.9877
		& 0.0310 & 0.9925 & 0.9885
		& 0.2759 & 0.9467 & 0.9362
		& 0.6284 & 0.7955 & 0.7722 \\
		
		KERPLE-log
		& 0.0298 & 0.9908 & 0.9874
		& 0.0299 & 0.9929 & 0.9879
		& 0.2685 & 0.9472 & 0.9388
		& 0.5927 & 0.7969 & 0.7818 \\
		
		KERPLE-power
		& 0.0294 & 0.9910 & 0.9872
		& 0.0298 & 0.9926 & 0.9873
		& 0.2710 & 0.9493 & 0.9382
		& 0.5082 & 0.8013 & 0.7910 \\
		
		Sandwich
		& 0.0324 & 0.9888 & 0.9844
		& 0.0303 & 0.9921 & 0.9867
		& 0.2710 & 0.9454 & 0.9349
		& 0.4728 & 0.8807 & 0.8782 \\
		\hline
		
	\end{tabular}
\end{table*}

\subsubsection{Analysis of Positional Encoding Methods}

To analyze the effect of positional encoding in \textbf{NIQIA}, we compared the proposed \textbf{DFRPE} with several representative positional encoding methods, including sinusoidal positional encoding~\cite{vaswani2017attention}, RoPE~\cite{su2024roformer}, T5 relative position bias~\cite{raffel2020exploring}, ALiBi~\cite{press2022train}, KERPLE~\cite{chi2022kerple}, and Sandwich~\cite{chi2023dissecting}. In this experiment, all models used the same \textbf{NIQIA} architecture, and only the positional encoding module was changed. Therefore, the results isolate the effect of different positional encoding strategies within the proposed framework.

Table~\ref{tab:pe_comparison_all} shows the results for speech intelligibility and speech quality metrics. The results show that positional encoding has a clear influence on prediction performance. However, no single positional encoding method achieved the best performance for all target metrics.

For intelligibility-related metrics, \textbf{DFRPE} achieved the best performance for ESTOI on both the seen and unseen test sets. This suggests that the proposed learnable relative positional bias is effective for modeling temporal relationships related to speech intelligibility. For STOI, \textbf{DFRPE} achieved the best LCC and SRCC on the seen test set and obtained competitive results on the unseen test set. Although KERPLE-log and RoPE achieved slightly better results for some unseen STOI evaluation items, the differences from \textbf{DFRPE} were small. For HASPI, \textbf{DFRPE} achieved the best performance on the seen test set, while RoPE and sinusoidal positional encoding performed better on the unseen test set.
For speech quality-related metrics, \textbf{DFRPE} achieved strong performance for HASQI and VISQOL-Audio. In particular, \textbf{DFRPE} obtained the best overall results for HASQI and achieved the best performance for VISQOL-Audio on both the seen and unseen test sets. For PESQ-NB, \textbf{DFRPE} achieved the best performance on the seen test set and remained close to the best-performing method on the unseen test set. For PESQ-WB and VISQOL-Speech, other positional encoding methods achieved better results in some evaluation items, indicating that fixed-form or alternative relative positional encoding methods can also be effective for certain quality-related targets.

To further examine the behavior of \textbf{DFRPE}, Figs.~\ref{fig:dfrpe_bias_estoi} and~\ref{fig:dfrpe_bias_visqol_audio} visualize the learned relative positional biases for ESTOI and VISQOL-Audio prediction, respectively. In these figures, the horizontal axis indicates the relative distance between the query and key positions, and the vertical axis indicates the learned bias value added to the attention logits. Each curve represents one attention head, and each subfigure corresponds to one Transformer encoder layer.
As shown in Fig.~\ref{fig:dfrpe_bias_estoi}, the learned bias functions for ESTOI exhibit clear and structured variations along the relative distance axis. In addition, the bias functions differ across attention heads and encoder layers. This indicates that \textbf{DFRPE} does not rely on a single predefined positional function, but learns head- and layer-dependent relative positional biases from the training data. Several heads show strong variations around zero relative distance, suggesting that local temporal relationships are important for ESTOI prediction.
Similarly, Fig.~\ref{fig:dfrpe_bias_visqol_audio} shows that the learned relative positional biases for VISQOL-Audio also exhibit structured patterns across attention heads. This suggests that \textbf{DFRPE} can learn task-dependent positional bias patterns not only for intelligibility-related prediction but also for quality-related prediction. The different bias shapes observed in ESTOI and VISQOL-Audio further indicate that different speech assessment metrics may require different temporal positional modeling patterns.
These observations support the motivation of \textbf{DFRPE} as a learnable relative positional encoding method. Instead of imposing a fixed linear, logarithmic, power, or cosine-based bias function, \textbf{DFRPE} allows the attention mechanism to adapt the relative positional bias according to the target speech assessment task.

Overall, these results indicate that positional encoding plays an important role in \textbf{NIQIA}. \textbf{DFRPE} did not achieve the best result for every metric and evaluation condition. Nevertheless, \textbf{DFRPE} showed strong and stable performance across different speech quality and intelligibility assessment tasks, and achieved the best or competitive results for several metrics, including ESTOI, HASQI, and VISQOL-Audio. These results suggest that \textbf{DFRPE} is an effective and flexible learnable relative positional encoding method within the proposed \textbf{NIQIA} framework.

\section{Conclusion}
In this study, we proposed \textbf{NIQIA}, a general deep learning-based framework for non-intrusive speech quality and intelligibility assessment. The proposed framework can be trained to predict various objective metrics, including STOI, ESTOI, HASPI, PESQ, VISQOL, and HASQI, using a common network architecture with different training targets. Experimental results on the VoiceBank-DEMAND dataset showed that NIQIA achieved competitive or superior prediction performance compared with existing non-intrusive assessment models across multiple speech quality and intelligibility metrics.

We further investigated the effectiveness of the main components of NIQIA through ablation studies and activation function comparisons. The results showed that the Transformer encoder played an important role in temporal context modeling, while Attention Pooling generally improved utterance-level score prediction by adaptively aggregating frame-level representations. In addition, Maxout activation achieved strong performance across different assessment targets, particularly for STOI, ESTOI, and several speech quality metrics. These findings support the effectiveness of the proposed network design for non-intrusive speech assessment.

Finally, we introduced \textbf{DFRPE}, a learnable relative positional encoding method based on derivative-aware distance features, and compared it with several existing positional encoding methods. The results showed that the effectiveness of positional encoding depends on the target metric. DFRPE achieved particularly strong performance for ESTOI, HASQI, and VISQOL-Audio on both seen and unseen test sets. Visualizations of the learned relative positional biases further showed that DFRPE can learn different positional patterns across attention heads, encoder layers, and assessment targets. Overall, these results demonstrate the flexibility of NIQIA across different speech assessment metrics and the effectiveness of DFRPE in modeling temporal relationships within the proposed framework.

\bibliographystyle{IEEEtran}
\bibliography{refs}

\begin{thebibliography}{10}
\providecommand{\url}[1]{#1}
\csname url@samestyle\endcsname
\providecommand{\newblock}{\relax}
\providecommand{\bibinfo}[2]{#2}
\providecommand{\BIBentrySTDinterwordspacing}{\spaceskip=0pt\relax}
\providecommand{\BIBentryALTinterwordstretchfactor}{4}
\providecommand{\BIBentryALTinterwordspacing}{\spaceskip=\fontdimen2\font plus
\BIBentryALTinterwordstretchfactor\fontdimen3\font minus \fontdimen4\font\relax}
\providecommand{\BIBforeignlanguage}[2]{{%
\expandafter\ifx\csname l@#1\endcsname\relax
\typeout{** WARNING: IEEEtran.bst: No hyphenation pattern has been}%
\typeout{** loaded for the language `#1'. Using the pattern for}%
\typeout{** the default language instead.}%
\else
\language=\csname l@#1\endcsname
\fi
#2}}
\providecommand{\BIBdecl}{\relax}
\BIBdecl

\bibitem{li2021multi}
H.~Li and J.~Yamagishi, ``Multi-metric optimization using generative adversarial networks for near-end speech intelligibility enhancement,'' \emph{IEEE/ACM Trans. Audio, Speech, Lang. Process.}, vol.~29, pp. 3000--3011, 2021.

\bibitem{loizou2007speech}
P.~C. Loizou, \emph{Speech enhancement: theory and practice}.\hskip 1em plus 0.5em minus 0.4em\relax CRC Press, 2007.

\bibitem{kates2022overview}
J.~M. Kates and K.~H. Arehart, ``An overview of the haspi and hasqi metrics for predicting speech intelligibility and speech quality for normal hearing, hearing loss, and hearing aids,'' \emph{Hear. Res.}, vol. 426, p. 108608, 2022.

\bibitem{tu22b_interspeech}
{Zehai Tu and Ning Ma and Jon Barker}, ``{Unsupervised Uncertainty Measures of Automatic Speech Recognition for Non-intrusive Speech Intelligibility Prediction},'' in \emph{Proc. Interspeech}, {2022}, pp. {3493--3497}.

\bibitem{wang23qa_interspeech}
H.~Wang, T.~Thebaud, J.~Villalba, M.~Sydnor, B.~Lammers, N.~Dehak, and L.~Moro-Velazquez, ``Duta-vc: A duration-aware typical-to-atypical voice conversion approach with diffusion probabilistic model,'' in \emph{Proc. Interspeech}, 2023, pp. 1548--1552.

\bibitem{barker20221st}
J.~Barker, M.~Akeroyd, T.~J. Cox, J.~F. Culling, J.~Firth, S.~Graetzer, H.~Griffiths, L.~Harris, G.~Naylor, Z.~Podwinska \emph{et~al.}, ``The 1st clarity prediction challenge: A machine learning challenge for hearing aid intelligibility prediction.'' in \emph{Proc. Interspeech}, 2022, pp. 3508--3512.

\bibitem{barker20242nd}
J.~Barker, M.~A. Akeroyd, W.~Bailey, T.~J. Cox, J.~F. Culling, J.~Firth, S.~Graetzer, and G.~Naylor, ``The 2nd clarity prediction challenge: A machine learning challenge for hearing aid intelligibility prediction,'' in \emph{Proc. IEEE Int. Conf. Acoust., Speech Signal Process. (ICASSP)}, 2024, pp. 11\,551--11\,555.

\bibitem{international1996methods}
I.~T. U. T.~S. Sector, \emph{Methods for subjective determination of transmission quality}.\hskip 1em plus 0.5em minus 0.4em\relax International Telecommunication Union, 1996.

\bibitem{rix2001perceptual}
A.~W. Rix, J.~G. Beerends, M.~P. Hollier, and A.~P. Hekstra, ``Perceptual evaluation of speech quality (pesq)-a new method for speech quality assessment of telephone networks and codecs,'' in \emph{Proc. IEEE Int. Conf. Acoust., Speech Signal Process. (ICASSP)}, vol.~2, 2001, pp. 749--752.

\bibitem{beerends2013perceptual}
J.~G. Beerends, C.~Schmidmer, J.~Berger, M.~Obermann, R.~Ullmann, J.~Pomy, and M.~Keyhl, ``Perceptual objective listening quality assessment (polqa), the third generation itu-t standard for end-to-end speech quality measurement part i—temporal alignment,'' \emph{J. Audio Eng. Soc.}, vol.~61, no.~6, pp. 366--384, 2013.

\bibitem{hines2015visqol}
A.~Hines, J.~Skoglund, A.~C. Kokaram, and N.~Harte, ``Visqol: an objective speech quality model,'' \emph{EURASIP Journal on Audio, Speech, and Music Processing}, vol. 2015, no.~1, p.~13, 2015.

\bibitem{kates2010hearing}
J.~M. Kates and K.~H. Arehart, ``The hearing-aid speech quality index (hasqi),'' \emph{J. Audio Eng. Soc.}, vol.~58, no.~5, pp. 363--381, 2010.

\bibitem{kates2014hearing}
J.~Kates and K.~Arehart, ``The hearing-aid speech quality index (hasqi) version 2,'' \emph{J. Audio Eng. Soc.}, vol.~62, no.~3, pp. 99--117, 2014.

\bibitem{taal2011algorithm}
C.~H. Taal, R.~C. Hendriks, R.~Heusdens, and J.~Jensen, ``An algorithm for intelligibility prediction of time--frequency weighted noisy speech,'' \emph{IEEE Trans. Audio, Speech, Lang. Process.}, vol.~19, no.~7, pp. 2125--2136, 2011.

\bibitem{jensen2016algorithm}
J.~Jensen and C.~H. Taal, ``An algorithm for predicting the intelligibility of speech masked by modulated noise maskers,'' \emph{IEEE/ACM Trans. Audio, Speech, Lang. Process.}, vol.~24, no.~11, pp. 2009--2022, 2016.

\bibitem{kates2014haspi}
J.~M. Kates and K.~H. Arehart, ``The hearing-aid speech perception index (haspi),'' \emph{Speech Commun.}, vol.~65, pp. 75--93, 2014.

\bibitem{kates2021hearing}
------, ``The hearing-aid speech perception index (haspi) version 2,'' \emph{Speech Commun.}, vol. 131, pp. 35--46, 2021.

\bibitem{ravanelli2018speaker}
M.~Ravanelli and Y.~Bengio, ``Speaker recognition from raw waveform with sincnet,'' in \emph{Proc. IEEE Spoken Lang. Technol. Workshop (SLT)}, 2018, pp. 1021--1028.

\bibitem{simonyan2014very}
K.~Simonyan and A.~Zisserman, ``Very deep convolutional networks for large-scale image recognition,'' \emph{arXiv preprint arXiv:1409.1556}, 2014.

\bibitem{vaswani2017attention}
A.~Vaswani, N.~Shazeer, N.~Parmar, J.~Uszkoreit, L.~Jones, A.~N. Gomez, {\L}.~Kaiser, and I.~Polosukhin, ``Attention is all you need,'' \emph{Adv. Neural Inf. Process. Syst.}, vol.~30, 2017.

\bibitem{feng2022nonintrusive}
Y.~Feng and F.~Chen, ``Nonintrusive objective measurement of speech intelligibility: A review of methodology,'' \emph{Biomed. Signal Process. Control}, vol.~71, p. 103204, 2022.

\bibitem{chen2013predicting}
F.~Chen, O.~Hazrati, and P.~C. Loizou, ``Predicting the intelligibility of reverberant speech for cochlear implant listeners with a non-intrusive intelligibility measure,'' \emph{Biomed. Signal Process. Control}, vol.~8, no.~3, pp. 311--314, 2013.

\bibitem{falk2010non}
T.~H. Falk, C.~Zheng, and W.-Y. Chan, ``A non-intrusive quality and intelligibility measure of reverberant and dereverberated speech,'' \emph{IEEE Trans. Audio, Speech, Lang. Process.}, vol.~18, no.~7, pp. 1766--1774, 2010.

\bibitem{ooster2018prediction}
J.~Ooster, R.~Huber, and B.~T. Meyer, ``Prediction of perceived speech quality using deep machine listening.'' in \emph{Proc. Interspeech}, 2018, pp. 976--980.

\bibitem{ooster2019improving}
J.~Ooster and B.~T. Meyer, ``Improving deep models of speech quality prediction through voice activity detection and entropy-based measures,'' in \emph{Proc. IEEE Int. Conf. Acoust., Speech Signal Process. (ICASSP)}, 2019, pp. 636--640.

\bibitem{gamper2019intrusive}
H.~Gamper, C.~K. Reddy, R.~Cutler, I.~J. Tashev, and J.~Gehrke, ``Intrusive and non-intrusive perceptual speech quality assessment using a convolutional neural network,'' in \emph{Proc. IEEE Workshop Appl. Signal Process. Audio Acoust. (WASPAA)}, 2019, pp. 85--89.

\bibitem{avila2019non}
A.~R. Avila, H.~Gamper, C.~Reddy, R.~Cutler, I.~Tashev, and J.~Gehrke, ``Non-intrusive speech quality assessment using neural networks,'' in \emph{Proc. IEEE Int. Conf. Acoust., Speech Signal Process. (ICASSP)}, 2019, pp. 631--635.

\bibitem{reddy2021dnsmos}
C.~K. Reddy, V.~Gopal, and R.~Cutler, ``Dnsmos: A non-intrusive perceptual objective speech quality metric to evaluate noise suppressors,'' in \emph{Proc. IEEE Int. Conf. Acoust., Speech Signal Process. (ICASSP)}, 2021, pp. 6493--6497.

\bibitem{Fu2018QualityNetAE}
\BIBentryALTinterwordspacing
S.-W. Fu, Y.~Tsao, H.-T. Hwang, and H.~Wang, ``Quality-net: An end-to-end non-intrusive speech quality assessment model based on blstm,'' in \emph{Proc. Interspeech}, 2018. [Online]. Available: \url{https://api.semanticscholar.org/CorpusID:52013935}
\BIBentrySTDinterwordspacing

\bibitem{lo19_interspeech}
C.-C. Lo, S.-W. Fu, W.-C. Huang, X.~Wang, J.~Yamagishi, Y.~Tsao, and H.-M. Wang, ``{MOSNet: Deep Learning-Based Objective Assessment for Voice Conversion},'' in \emph{Proc. Interspeech}, 2019, pp. 1541--1545.

\bibitem{leng2021mbnet}
Y.~Leng, X.~Tan, S.~Zhao, F.~Soong, X.-Y. Li, and T.~Qin, ``Mbnet: Mos prediction for synthesized speech with mean-bias network,'' in \emph{Proc. IEEE Int. Conf. Acoust., Speech Signal Process. (ICASSP)}, 2021, pp. 391--395.

\bibitem{yu21_interspeech}
M.~Yu, C.~Zhang, Y.~Xu, S.-X. Zhang, and D.~Yu, ``{MetricNet: Towards Improved Modeling For Non-Intrusive Speech Quality Assessment},'' in \emph{Proc. Interspeech}, 2021, pp. 2142--2146.

\bibitem{liang23d_interspeech}
X.~Liang, F.~Cumlin, C.~Schüldt, and S.~Chatterjee, ``{DeePMOS: Deep Posterior Mean-Opinion-Score of Speech},'' in \emph{Proc. Interspeech}, 2023, pp. 526--530.

\bibitem{9306495}
R.~E. Zezario, S.-W. Fu, C.-S. Fuh, Y.~Tsao, and H.-M. Wang, ``Stoi-net: A deep learning based non-intrusive speech intelligibility assessment model,'' in \emph{Proc. Asia-Pacific Signal Inf. Process. Assoc. Annu. Summit Conf. (APSIPA ASC)}, 2020, pp. 482--486.

\bibitem{9053366}
X.~Dong and D.~S. Williamson, ``An attention enhanced multi-task model for objective speech assessment in real-world environments,'' in \emph{Proc. IEEE Int. Conf. Acoust., Speech Signal Process. (ICASSP)}, 2020, pp. 911--915.

\bibitem{9905733}
R.~E. Zezario, S.-W. Fu, F.~Chen, C.-S. Fuh, H.-M. Wang, and Y.~Tsao, ``Deep learning-based non-intrusive multi-objective speech assessment model with cross-domain features,'' \emph{IEEE/ACM Trans. Audio, Speech, Lang. Process.}, vol.~31, pp. 54--70, 2023.

\bibitem{zezario2024study}
R.~E. Zezario, Y.-W. Chen, S.-W. Fu, Y.~Tsao, H.-M. Wang, and C.-S. Fuh, ``A study on incorporating whisper for robust speech assessment,'' in \emph{Proc. IEEE Int. Conf. Multimedia Expo (ICME)}, 2024, pp. 1--6.

\bibitem{9687972}
H.-T. Chiang, Y.-C. Wu, C.~Yu, T.~Toda, H.-M. Wang, Y.-C. Hu, and Y.~Tsao, ``Hasa-net: A non-intrusive hearing-aid speech assessment network,'' in \emph{Proc. IEEE Autom. Speech Recognit. Understanding Workshop (ASRU)}, 2021, pp. 907--913.

\bibitem{dufter2022position}
P.~Dufter, M.~Schmitt, and H.~Sch{\"u}tze, ``Position information in transformers: An overview,'' \emph{Comput. Linguistics}, vol.~48, no.~3, pp. 733--763, 2022.

\bibitem{raffel2020exploring}
C.~Raffel, N.~Shazeer, A.~Roberts, K.~Lee, S.~Narang, M.~Matena, Y.~Zhou, W.~Li, and P.~J. Liu, ``Exploring the limits of transfer learning with a unified text-to-text transformer,'' \emph{J. Mach. Learn. Res.}, vol.~21, no. 140, pp. 1--67, 2020.

\bibitem{press2022train}
\BIBentryALTinterwordspacing
O.~Press, N.~Smith, and M.~Lewis, ``Train short, test long: Attention with linear biases enables input length extrapolation,'' in \emph{Proc. Int. Conf. Learn. Represent. (ICLR)}, 2022. [Online]. Available: \url{https://openreview.net/forum?id=R8sQPpGCv0}
\BIBentrySTDinterwordspacing

\bibitem{chi2022kerple}
T.-C. Chi, T.-H. Fan, P.~J. Ramadge, and A.~Rudnicky, ``Kerple: Kernelized relative positional embedding for length extrapolation,'' \emph{Adv. Neural Inf. Process. Syst.}, vol.~35, pp. 8386--8399, 2022.

\bibitem{chi2023dissecting}
T.-C. Chi, T.-H. Fan, A.~Rudnicky, and P.~Ramadge, ``Dissecting transformer length extrapolation via the lens of receptive field analysis,'' in \emph{Proc. Annu. Meeting Assoc. Comput. Linguistics (ACL)}, 2023, pp. 13\,522--13\,537.

\bibitem{su2024roformer}
J.~Su, M.~Ahmed, Y.~Lu, S.~Pan, W.~Bo, and Y.~Liu, ``Roformer: Enhanced transformer with rotary position embedding,'' \emph{Neurocomputing}, vol. 568, p. 127063, 2024.

\bibitem{nair2010rectified}
V.~Nair and G.~E. Hinton, ``Rectified linear units improve restricted boltzmann machines,'' in \emph{Proc. Int. Conf. Mach. Learn. (ICML)}, 2010, pp. 807--814.

\bibitem{goodfellow2013maxout}
I.~Goodfellow, D.~Warde-Farley, M.~Mirza, A.~Courville, and Y.~Bengio, ``Maxout networks,'' in \emph{Proc. Int. Conf. Mach. Learn. (ICML)}, 2013, pp. 1319--1327.

\bibitem{valentinibotinhao16_interspeech}
C.~Valentini-Botinhao, X.~Wang, S.~Takaki, and J.~Yamagishi, ``{Speech Enhancement for a Noise-Robust Text-to-Speech Synthesis System Using Deep Recurrent Neural Networks},'' in \emph{Proc. Interspeech}, 2016, pp. 352--356.

\bibitem{veaux2013voice}
C.~Veaux, J.~Yamagishi, and S.~King, ``The voice bank corpus: Design, collection and data analysis of a large regional accent speech database,'' in \emph{Proc. Int. Conf. Oriental COCOSDA/Asian Spoken Lang. Res. Eval. (O-COCOSDA/CASLRE)}, 2013, pp. 1--4.

\bibitem{thiemann2013diverse}
J.~Thiemann, N.~Ito, and E.~Vincent, ``The diverse environments multi-channel acoustic noise database (demand): A database of multichannel environmental noise recordings,'' in \emph{Proc. Meetings Acoust.}, vol.~19, no.~1, 2013, p. 035081.

\bibitem{loshchilov2017decoupled}
I.~Loshchilov and F.~Hutter, ``Decoupled weight decay regularization,'' \emph{arXiv preprint arXiv:1711.05101}, 2017.

\bibitem{elfwing2018sigmoid}
S.~Elfwing, E.~Uchibe, and K.~Doya, ``Sigmoid-weighted linear units for neural network function approximation in reinforcement learning,'' \emph{Neural Netw.}, vol. 107, pp. 3--11, 2018.

\bibitem{hendrycks2016gaussian}
D.~Hendrycks and K.~Gimpel, ``Gaussian error linear units (gelus),'' \emph{arXiv preprint arXiv:1606.08415}, 2016.

\bibitem{he2015delving}
K.~He, X.~Zhang, S.~Ren, and J.~Sun, ``Delving deep into rectifiers: Surpassing human-level performance on imagenet classification,'' in \emph{Proc. IEEE Int. Conf. Comput. Vis. (ICCV)}, 2015, pp. 1026--1034.

\bibitem{maas2013rectifier}
A.~L. Maas, A.~Y. Hannun, A.~Y. Ng \emph{et~al.}, ``Rectifier nonlinearities improve neural network acoustic models,'' in \emph{Proc. Int. Conf. Mach. Learn. (ICML)}, vol.~30, no.~1, 2013, p.~3.

\bibitem{schill2024comparing}
L.~F. Schill, T.~Piechowiak, C.~Laroche, and P.~Mowlaee, ``Comparing neural network architectures for non-intrusive speech quality prediction,'' \emph{Speech Commun.}, vol. 165, p. 103123, 2024.

\end{thebibliography}

\end{document}